\documentclass{jfm}

\makeatletter
\@ifundefined{mathindent}{\newdimen\mathindent}{}
\makeatother

\AtBeginDocument{%
  \mathindent=0pt
  \setlength{\displayindent}{0pt}
  \setlength{\displaywidth}{\linewidth}
}

\usepackage{graphicx}
\usepackage{newtxtext}
\usepackage{newtxmath}
\usepackage{natbib}
\usepackage{hyperref}
\hypersetup{
    colorlinks = true,
    urlcolor   = blue,
    citecolor  = black,
}

\usepackage{amsmath} 
\usepackage{wrapfig} 
\usepackage{subcaption} 
\usepackage{booktabs} 
\newcommand{\bvec}[1]{\mathbf{#1}}
\newcommand{\n}[1]{\mathrm{#1}} 

\newcommand{\eq}[1]{\label{eq:#1}}
\newcommand{\refeq}[1]{$\eqref{eq:#1}$}
\newcommand{\fig}[1]{\label{fig:#1}}
\newcommand{\reffig}[1]{$\ref{fig:#1}$}
\newcommand{\sect}[1]{\label{sec:#1}} 
\newcommand{\refsect}[1]{$\ref{sec:#1}$}

\newcommand{\cO}{\textit{O}}

\graphicspath{ {./Figures/} }

\title{Inertial slender-body theory for a particle translating and rotating in a linear velocity field}

\author{Anmol Joshi\aff{1} 
 \and Donald L. Koch\aff{1}
 \corresp{\email{dlk15@cornell.edu}}}

\affiliation{\aff{1}Robert Frederick Smith School of Chemical and Biomolecular Engineering, Cornell University, Ithaca, NY 14853, USA}

\begin{document}

\maketitle

\begin{abstract}
We develop a finite-inertia slender-body theory for freely suspended slender fibers translating and rotating in general linear flows. The theory extends a previous formulation for steady fiber translation by retaining transient effects in a fiber-attached reference frame. At the fiber-length scale, the disturbance flow satisfies the transient linearized Navier–Stokes equations, including convection by the imposed linear flow and the relative fiber–fluid motion. This outer solution is solved in Fourier space and matched to a quasi-two-dimensional Navier-Stokes inner solution at the fiber-diameter scale. The theory is applied first to a freely settling fiber in a quiescent fluid. Comparisons with quasi-steady models show that Stokesian rotational resistance becomes inaccurate once the settling Reynolds number is order unity, while an improved model incorporating Oseen-flow rotational resistance agrees more closely with the full transient calculation and available experiments. We then evaluate the rotation of a neutrally buoyant fiber in planar extensional flow. For a fiber lying in the extensional plane, fluid inertia alters the angular dependence of the rate of rotation of the fiber toward the extensional axis compared with the Jeffery rotation for Stokes flow, introducing higher order harmonics with the leading effect at $O(\n{Re}_E)$ arising in the second harmonic. Here, $\n{Re}_E$ is the Reynolds number based on the strain rate. 
\end{abstract}

\begin{keywords}

\end{keywords} 

\section{Introduction} 

In this paper, we present an inertial linear-flow slender-body theory (SBT) that captures the effects of fluid inertia on the scale of the length as well as the characteristic diameter of a slender fiber moving in a general linear flow field. The transport and motion of slender fibers in fluids arise in a range of industrial and environmental contexts, including sedimentation, pollutant dispersion, and particle-laden flows in manufacturing processes. In each of these applications, fluid inertia plays a critical role in determining fiber dynamics and significantly impacts the efficiency and outcomes of the underlying processes. 
\\[6pt] 
The interactions of spherical particles with imposed flows and with one another have been extensively studied using experiments, theoretical analyses, and numerical simulations (\cite{batchelor1972sedimentation,nguyen2005sedimentation,subramanian2008evolution,gerard2020analysis,batchelor1972determination,saffman1965lift,mclaughlin1991inertial}). In contrast, understanding of the dynamics of nonspherical particles remains limited, with significantly fewer studies available in the literature. A major challenge in numerically simulating the dynamics of nonspherical particles in fluid, particularly those with moderate to high aspect ratios, lies in the substantial computational cost associated with simultaneously resolving the flow field at both the widely disparate particle length scales and in the far-field. In this context, slender-body theory (SBT) offers an efficient and tractable framework by decoupling the problem into two distinct flow regimes—one at the scale of the particle diameter and the other at the scale of the particle length—and asymptotically matching the two solutions to construct a uniformly valid approximation for the flow field around the particle. However, traditional SBT models, based on Stokes flow, often rely on simplifications that do not fully capture the complex interactions between the particle and the surrounding fluid, especially at Reynolds numbers, which are not small. By formulating and validating a more comprehensive SBT that accounts for fluid inertia, we aim to establish a robust framework for better understanding and predicting fiber dynamics, ultimately improving the reliability of models used in both scientific investigations and practical engineering applications. 
\\[6pt] 
In a preceding paper, we introduced an inertial slender-body theory (SBT) for steady relative translation between a slender fiber and the surrounding fluid when the Reynolds number ($\n{Re}_D$) based on the characteristic fiber diameter is $\cO(1)$. This work \cite{joshi2026inertial} is currently under review at the \textit{Journal of Fluid Mechanics}. In the present paper, we extend this framework to incorporate transient effects associated with the coupled translation and rotation of a slender fiber in a general linear flow field. We refer to the resulting formulation as the linear-flow SBT. The steady-translation theory on which this extension is based was validated by comparison with experiments and fully resolved numerical simulations. In particular, the Oseen-flow outer solution, matched to a quasi-two-dimensional Navier-Stokes inner solution, was found to accurately predict the drag and lift forces for $\mathrm{Re}_D \lesssim 10$, as well as the torque due to relative translation for $\mathrm{Re}_D \lesssim 1$. At larger values of $\mathrm{Re}_D$, an accurate prediction of the fiber-translation-induced inertial torque requires the inclusion of potential-flow disturbances in the outer solution. Since the linear-flow SBT developed here extends the Oseen-based formulation and does not include these potential-flow contributions, we restrict the calculations considered in this paper to cases for which $\mathrm{Re}_D \leq 1$. 
\\[6pt] 
We apply the linear-flow SBT to two distinct scenarios. Firstly, we study the orientation dynamics and settling velocity of a slender fiber freely settling in a quiescent fluid. Although the ambient flow is quiescent in the laboratory frame, a translating and rotating fiber experiences an effective linear flow in the fiber-attached reference frame, making this problem a natural application of the linear-flow SBT framework.  
\\[6pt] 
In rivers, oceans and atmospheric flows, elongated particles such as microplastic fibers, algae, plankton and ice crystals are rarely exposed to quiescent conditions. Instead, they are continually perturbed by local velocity gradients, turbulence, collisions and spatially varying fluid motion. Nevertheless, the quiescent settling problem remains a fundamental building block for understanding their dynamics in more complicated flows. It determines the transient rate at which an isolated fiber returns to its equilibrium orientation after being disturbed by the surrounding flow and, equally importantly, the settling rate of the fiber as it rotates towards the equilibrium orientation. Thus, studying transient settling in a quiescent fluid provides the baseline relaxation dynamics needed to interpret fiber motion in shear, cellular flows, turbulence and particle-laden suspensions in several naturally and industrially occurring settings. For instance, in natural settings, the orientation and transport of microplastics, algae, and plankton in shear flows determine their spatial distribution in rivers and oceans (\cite{khatmullina2017settling}). Similarly, the orientation of elongated ice crystals settling in atmospheric turbulence affects the scattering of radiation by clouds, with important implications for weather and climate modeling (\cite{cho1981orientation,westbrook2010doppler,yang2015radiative}). 
\\[6pt] 
The sedimentation of slender fibers also plays a critical role in several industrial applications, including textile and pharmaceutical manufacturing, as well as wastewater treatment (\cite{Bossis1989,Yamane2000,Bertrand2005}). Achieving desirable properties in final products often depends on controlling the settling behavior of these fibers. Fibrous materials are also prevalent in construction, automotive, and aerospace industries where understanding their settling behavior is important to optimizing material properties and performance (\cite{Toll1998,Advani1990}). In the paper and pulp industry, for instance, fiber alignment under high-speed flows strongly influences the structural integrity of the final material (\cite{lundell2011fluid,holm2005fluid,carlsson2007fiber}). 
\\[6pt]
Despite its practical significance, the settling behavior of slender fibers in a quiescent fluid poses a subtle challenge from a fluid mechanical perspective. Under the Stokes flow approximation, the rotational dynamics of such fibers are degenerate, meaning the fiber may, in principle, settle at any orientation relative to gravity. This degeneracy is lifted, however, when fluid inertia is introduced: even weak inertial effects give rise to a preferential torque that rotates the fiber toward a broadside configuration, with its long axis perpendicular to the direction of motion. As a result, the settling dynamics of slender fibers involve coupled translational and rotational motion, leading to the alteration of their orientations as they settle, which in turn affects their settling rate by an $\cO(1)$ amount. A thorough understanding of these dynamics is thus critical for predicting and controlling fiber behavior in industrial and natural settings as outlined in the preceding paragraphs. 
\\[6pt] 
Theoretical and computational investigations into the influence of finite fluid inertia on the coupling between evolving fiber orientation and the corresponding sedimentation rates remain scarce. This scarcity is mirrored by the gradual emergence of precise experimental measurements. Part of this delay stems from the challenges associated with conducting experiments at low Reynolds numbers and high aspect ratios—conditions under which available theories offer the greatest quantitative accuracy. In such regimes, inertial torques are inherently small, making the measurements highly sensitive to experimental imperfections and thereby complicating efforts to obtain reliable data. \cite{jayaweera1965behaviour} were among the earliest to report detailed measurements of drag coefficients for fibers and other particle shapes settling in liquid paraffin. While they made qualitative observations regarding inertial torques, no quantitative measurements were provided. \cite{bragg1974free} later conducted experiments that quantified inertial torques and compared their findings with a theoretical model. 
\\[6pt] 
Several experimental studies have since sought to validate the weakly inertial slender-body theory developed by \cite{khayat1989inertia}. Notably, \cite{newsom1994dynamics} investigated the alignment and rotational behavior of high–aspect ratio graphite fibers settling in quiescent air. More recently, \cite{lopez2017inertial} carried out systematic experiments on fiber trajectories in a cellular flow and compared their results with various theoretical models, ranging from classical Stokes flow slender-body theory (\cite{batchelor1970slender}) to the formulation by \cite{khayat1989inertia}. Building on this body of work, \cite{roy2019inertial} measured the settling and rotational velocities of symmetric and asymmetric fibers at $O(1)$ Reynolds numbers based on fiber length, and found reasonable agreement with predictions from the model of \cite{khayat1989inertia}. Subsequently, \cite{cabrera2022experimental} investigated the settling of tungsten cylinders in glycerol and observed good agreement with the weakly inertial theory of \cite{khayat1989inertia}, though even better correspondence was found with the spheroid-based model developed by \cite{dabade2015effects}. A key limitation of existing theoretical models, including the weakly inertial theory of \cite{khayat1989inertia} and the spheroid-based model of \cite{dabade2015effects}, is that their accuracy is restricted to small fluid inertia—specifically when $\n{Re}_U \ll \ln(\kappa)$ and $\n{Re}_U \ll 1$, respectively. While the former can, in principle, accommodate $\n{Re}_U = O(1)$ for fibers with large aspect ratio ($\kappa$), our linear-flow SBT formulation remains accurate across a broader range, reliably capturing fiber dynamics even at moderate to high $\n{Re}_U$. 
\\[6pt] 
In the second application of the linear-flow SBT, we consider the motion of a neutrally buoyant slender fiber in a planar extensional flow. Planar extensional flow provides an interesting setting in which to examine the effects of finite fluid inertia towards the response of a slender fiber to an imposed linear flow. Unlike simple shear, where strain and vorticity are coupled, planar extension consists of pure strain and therefore isolates the effect of stretching and compression on the fiber orientation. It is known that a fiber in a planar extension has a stable orientation along the extensional axis. Since we are interested in studying the transient evolution of fiber orientation as the fiber rotates towards this stable orientation, this becomes a useful canonical problem for our linear-flow slender-body theory framework: the ambient flow is simple enough to admit a transparent interpretation, but still probes the essential ingredient of the formulation, namely the transient evolution of the fiber-induced disturbance and its convection by the ambient strain and relative fiber-fluid rotation at distances on the order of the fiber length, and how these affect the fiber rotational dynamics.  
\\[6pt] 
The problem is also relevant to many flows in which elongated particles are aligned by strong local extension. Extensional kinematics arise naturally in contraction flows, cross-slot and flow-focusing devices, filament spinning, fiber processing operations, and microfluidic alignment of rod-like particles. Experiments on fiber suspensions in planar extensional flows show strong alignment along the extensional axis, while recent work has emphasized that local extensional flows can produce long-range fiber alignment much more effectively than pure shear in some fibrillar materials (\cite{rahnama1995effect,ahmed2022local}). Thus, although planar extension, discussed in this paper, is idealized, it represents a fundamental local flow topology underlying a wide range of processing and suspension-flow applications. 
\\[6pt]  
We begin by developing a solution to the transient linearized Navier–Stokes equations at the scale of the fiber length, incorporating the convection of fluid momentum disturbances due to both the imposed flow and the relative fiber–fluid motion, formulated in a fiber-attached reference frame. This outer solution is then matched to a steady, two-dimensional full Navier–Stokes solution at the fiber diameter scale. The framework is described in detail in section \refsect{LFSBT_derivation}. The quiescent settling problem of an isolated fiber is considered in section \refsect{quiescent_settling}, and the rotational dynamics of a fiber in planar extension is studied in section \refsect{planar_extension}. Finally, we summarise our findings in section \refsect{conclusion}. 

\section{Inertial slender-body theory for freely suspended fibers in a general linear imposed flow} 
\sect{LFSBT_derivation}

In this section, we extend our previously developed inertial slender-body theory (SBT) for steady fiber-fluid translation (\cite{joshi2026inertial}) to model the dynamics of freely suspended slender fibers undergoing simultaneous translation and rotation in a general linear imposed flow. We begin by formulating the theoretical extension required to solve the transient linearized Navier–Stokes equations in the outer region (at distances from the fiber axis on the order of the fiber length), accounting for both translation and rotation of the fiber in a linear velocity field. The resulting outer solution is then asymptotically matched to a steady, two-dimensional full Navier–Stokes solution in the inner region, corresponding to distances on the order of the local fiber cross-sectional radius. The extended theory thus incorporates the effects of fluid inertia on the transient motion of a slender fiber in linear flow fields. 

\subsection{Using the transient linearized Navier-Stokes equations in the outer region}

We consider a fiber with half-length $l$ and a characteristic cross-sectional radius $a_0$ translating with a velocity $\mathbf{U}$ (relative to the imposed flow at the fiber centroid) and rotating with an angular velocity $\mathbf{\Omega}$ in a linear imposed field $\mathbf{u}^{\infty} = \mathbf{r \cdot \Gamma} $ in a Newtonian fluid. The aspect ratio of the fiber is $\kappa = l/a_0$. The translational and rotational Reynolds numbers based on the fiber half-length can then be defined as $\n{Re}_U = Ul/\nu$ and $\n{Re}_{\Omega} = \Omega l^2/\nu$ respectively. Similarly, $\n{Re}_{\Gamma} = \Gamma l^2/\nu$ is the Reynolds number based on the imposed shear rate. For such a fiber, the Navier-Stokes equations in the outer region in the reference frame that translates and rotates with the fiber can be written as:
\begin{gather}
\nabla \cdot \mathbf{u}^{rel} = 0  \eq{incompressibility_full} \\
\rho(\frac{\partial \mathbf{u}^{rel}}{\partial t} + \mathbf{u}^{rel} \cdot \nabla \mathbf{u}^{rel} + \frac{\n{d} \mathbf{U}}{\n{d}t} + (\frac{\n{d} \mathbf{\Omega}}{\n{d}t} \times \mathbf{r} ) + 2 \mathbf{\Omega} \times \mathbf{u}^{rel} + (\mathbf{\Omega} \times \mathbf{\Omega} \times r) ) = - \nabla p + \mu \nabla^{2} \mathbf{u}^{rel} + \mathbf{F} \eq{NS_full} 
\end{gather}
Here, $\mathbf{r}$ denotes the position vector of a point relative to the fiber centroid, $\mathbf{u}^{rel}$ denotes the fluid velocity relative to fiber translation and rotation in a reference frame that translates and rotates with the fiber, and $p$ is the fluid pressure. The relative velocity $\mathbf{u}^{rel}$ is given by, 
\begin{gather}
\mathbf{u}^{rel} (\bvec{r}) = ( \mathbf{r \cdot \Gamma} + \mathbf{u} ) - ( \mathbf{U} + \mathbf{\Omega} \times \mathbf{r} ) = \mathbf{u} + \mathbf{r} \cdot \mathbf{\Gamma}^R - \mathbf{U}
\end{gather} 
Here, $\mathbf{u}$ is the fluid velocity disturbance from the imposed flow $\mathbf{u}^{\infty}$ in the laboratory frame, and
\begin{gather}
\mathbf{r} \cdot \mathbf{\Gamma}^R = \mathbf{r \cdot \Gamma} - \mathbf{\Omega} \times \mathbf{r}.
\end{gather}
The last three terms on the left-hand side of equation \refeq{NS_full} represent angular acceleration, Coriolis force, and centrifugal acceleration, arising due to the non-inertial (rotating) reference frame. Finally, $\mathbf{F}$ represents the force per unit volume on the fluid due to the presence of the fiber.
\\[6pt]
Since the fluid is considered to be incompressible, the imposed velocity field $\mathbf{u}^{\infty} = \mathbf{r \cdot \Gamma} $ should satisfy trace($\mathbf{\Gamma}$) = 0, so that $ \nabla \cdot \mathbf{u}^{\infty} = 0. $
The Navier-Stokes equation in the fiber-attached reference frame satisfied by the imposed flow can therefore be written as:
\begin{gather}
\nabla \cdot \mathbf{u}^{\infty,rel} = 0 \eq{incompressibility_imposed} \\
\rho(\frac{\partial \mathbf{u}^{\infty,rel}}{\partial t} + \frac{\partial \mathbf{U}}{\partial t} + (\frac{\partial \mathbf{\Omega}}{\partial t} \times \mathbf{r} ) + \mathbf{u}^{\infty,rel} \cdot \nabla \mathbf{u}^{\infty,rel} + 2 \mathbf{\Omega} \times \mathbf{u}^{\infty,rel} + (\mathbf{\Omega} \times \mathbf{\Omega} \times \bvec{r}) ) \nonumber \\
= - \nabla p^{\infty} + \mu \nabla^2 \bvec{u}^{\infty,rel} \eq{NS_imposed} 
\end{gather}
Here, $\mathbf{u}^{\infty,rel}$ is the imposed flow relative to the fiber's translational and rotational motion, and is given as:
\begin{gather}
\mathbf{u}^{\infty,rel} (\bvec{r}) = \mathbf{r \cdot \Gamma} - ( \mathbf{U} + \mathbf{\Omega} \times \mathbf{r} ) = \mathbf{r} \cdot \mathbf{\Gamma}^R - \mathbf{U}
\end{gather} 
Subtracting equations \refeq{incompressibility_imposed} and \refeq{NS_imposed} from equations \refeq{incompressibility_full} and \refeq{NS_full} respectively, and dropping the non-linear term $\mathbf{u} \cdot \nabla \mathbf{u} $ results in the following linearized governing equations for the fluid velocity disturbance at position vector $\mathbf{r}$ relative to the fiber centroid:
\begin{gather}
\nabla \cdot \mathbf{u} = 0 \eq{incompressibility_dist} \\
\rho(\frac{\partial \mathbf{u}}{\partial t} - \mathbf{U} \cdot \nabla \mathbf{u} + \mathbf{r} \cdot \mathbf{\Gamma}^R \cdot \nabla \mathbf{u} + \mathbf{u} \cdot \mathbf{\Gamma}^R + 2(\mathbf{\Omega} \times \mathbf{u})) = -\nabla p + \mu \nabla^2 \mathbf{u} + \mathbf{F} \eq{NS_dist} 
\end{gather} 
The use of linearized Navier-Stokes equations is justified for the outer region owing to the fact that the velocity disturbances induced by the fiber on the surrounding fluid diminishes significantly at distances from the fiber axis much larger than $a_0$. When $\kappa \gg 1$, the velocity disturbance induced by the fiber on the fluid is $O(1/\n{ln}\kappa)$ relative to the fiber-fluid imposed flow $\mathbf{u}^{\infty,rel}$. In the outer region, where the fiber is treated as a line of point forces, the velocity disturbance induced by an individual point force decays as $1/r$ in Stokes flow. At finite Reynolds numbers, this decay is even more pronounced, following a $1/r^2$ trend beyond the inertial screening length and a $1/r$ trend in the wake behind the point force. Thus, the nonlinear disturbance-disturbance interaction remains small in the outer region, and the leading inertial effect is captured by retaining convection of the disturbance by the relative fiber-fluid motion. The use of an Oseen-type approximation for flows far from a particle, even at higher Reynolds numbers, has been supported by studies such as \cite{daniel2009clusters}, \cite{subramanian2008evolution}. These works showed that the experimentally observed spreading of clusters of sedimenting spheres could be predicted from Oseen source-flow interactions for Reynolds numbers as large as $\mathrm{Re}_D=300$, based on the sphere diameter, provided that the nonlinear drag law was used to relate the particle force to the relative particle--fluid velocity. 
\\[6pt] 
The effect of the fiber on the flow in the outer region (denoted by $\mathbf{F}$ in equation \refeq{NS_dist}) is captured by using a line distribution of forces acting on the fluid. This means, we have: 
\begin{gather}
\mathbf{F}(\mathbf{r}) = \int_{-1}^{1} l\n{d}s \mathbf{f}(s)\delta(\mathbf{r}-s\mathbf{p}l) \eq{fiber_force} 
\end{gather}
where, $s$ is a coordinate (scaled with $l$) along the fiber axis. The solution for the velocity field automatically satisfies the far-field boundary condition. At the fiber surface, the boundary condition is satisfied through the use of the inertial slender body theory (\cite{joshi2026inertial}) which determines the fiber force distribution $\mathbf{f}(s)$ in equation \refeq{fiber_force}. 
\begin{gather}
4\pi (\eta_{\perp}(s)(\bvec{I-pp})+\eta_{\parallel}(s) \bvec{pp}) \cdot (\bvec{U}+\bvec{\Omega} \times s \bvec{p} l - \bvec{u}^{\infty}(s) - \bvec{u}^I(s)) = \bvec{f}(s)\left(\n{ln}(2\kappa) + \n{ln}\left(\frac{(1-s^2)^{1/2}}{a(s)}\right)\right) \nonumber \\
+ \ \frac{1}{2}\int_{-1}^{1}\frac{\bvec{f}(s')-\bvec{f}(s)}{|s-s'|} \n{d}s' + \frac{1}{2}(\bvec{I}-2\bvec{pp})\cdot \bvec{f}(s) \eq{integral_eqn_SBT} 
\end{gather} 
In equation \refeq{integral_eqn_SBT}, the local matching coefficients $\eta_{\perp}(s)$ and $\eta_{\parallel}(s)$ are functions of the Reynolds number $\n{Re}_{D\perp}^{rel} (s)$ based on the local fiber cross-sectional diameter $D(s) = 2a(s)$ and the relative fiber-fluid imposed flow perpendicular to the fiber axis, 
\begin{gather}
\n{Re}_{D\perp}^{rel} (s)= \frac{|(\bvec{I}-\bvec{pp}) \cdot \bvec{u}^{\infty,rel}(s\bvec{p})| D(s)}{\nu} 
\end{gather} 
These matching coefficients capture the effect of matching the transient linearized Navier–Stokes outer solution to a steady two-dimensional Navier–Stokes inner solution. These coefficients are derived in detail in section (2.2) of \cite{joshi2026inertial}. $\bvec{u}^I$ denotes the non-singular or the inertial part of the fluid velocity disturbance produced by the fiber, obtained by subtracting from the velocity disturbance $\mathbf{u}$ the corresponding disturbance in Stokes flow. The expression for $\mathbf{u}^I$ is provided later in this section. 
The velocity field in the outer region is obtained by solving equations \refeq{incompressibility_dist}-\refeq{integral_eqn_SBT} in Fourier space. If we define the spatial Fourier transform for a three-dimensional time-evolving vector field as:
\begin{gather}
\hat{\mathbf{g}}(\mathbf{k},t) = \int_{\mathbf{r}\in\mathbb{R}^3} \mathbf{g}(\mathbf{r},t) e^{-2\pi i \mathbf{k} \cdot \mathbf{r}} \n{d}\mathbf{r}
\end{gather}
and the corresponding inverse transform as:
\begin{gather}
\mathbf{g}(\mathbf{r},t) = \int_{\mathbf{k}\in\mathbb{R}^3} \hat{\mathbf{g}}(\mathbf{k},t) e^{2\pi i \mathbf{k} \cdot \mathbf{r}} \n{d}\mathbf{k} \eq{IFT} 
\end{gather}
then the governing equations for the velocity disturbance (equations \refeq{incompressibility_dist} and \refeq{NS_dist}) become in Fourier space:
\begin{gather}
\mathbf{k} \cdot \hat{\mathbf{u}} = 0 \eq{incompressibility_dist_FT} \\
\rho(\frac{\partial \hat{\mathbf{u}}}{\partial t} - (2\pi i \mathbf{k} \cdot \mathbf{U}) \hat{\mathbf{u}} - \mathbf{k} \cdot (\mathbf{\Gamma}^R)^T \cdot \nabla_{k} \hat{\mathbf{u}} + \hat{\mathbf{u}} \cdot \mathbf{\Gamma}^R + 2(\mathbf{\Omega} \times \hat{\mathbf{u}})) = -(2\pi i \mathbf{k})\hat{p} - (2 \pi k)^2 \hat{\mathbf{u}} + \hat{\mathbf{F}} \eq{NS_dist_FT} 
\end{gather}
Multiplying equation \refeq{NS_dist_FT} by the orthogonal projector $(\mathbf{I}-\frac{\mathbf{kk}}{k^2})$ in Fourier space and using equation \refeq{incompressibility_dist_FT} results in: 
\begin{gather}
\frac{\partial \hat{\mathbf{u}}}{\partial t} - \mathbf{k} \cdot (\mathbf{\Gamma}^R)^T \cdot \nabla_{k} \hat{\mathbf{u}} = (2\pi i \mathbf{k} \cdot \mathbf{U}) \hat{\mathbf{u}} - (\mathbf{I}-\frac{2 \mathbf{kk}}{k^2}) \cdot (\mathbf{\Gamma}^R)^T \cdot \hat{\mathbf{u}} \nonumber \\
- 2 (\mathbf{I}-\frac{2 \mathbf{kk}}{k^2}) \cdot \mathbf{W}^T \cdot \hat{\mathbf{u}} - \nu (2 \pi k)^2 \hat{\mathbf{u}} + \frac{1}{\rho} (\mathbf{I}-\frac{\mathbf{kk}}{k^2}) \cdot \hat{\mathbf{F}} \eq{NS_dist_FT_transverse}
\end{gather}
In the above equation, the anti-symmetric tensor $W_{ij} = \varepsilon_{ijk}\Omega_k$ captures the convective effect of fiber rotation on the velocity disturbance field. 
Equation \refeq{NS_dist_FT_transverse} is solved by applying the method of characteristics, which converts it into an ordinary differential equation (ODE) with respect to time $\tau$ along the characteristic trajectories given by:
\begin{gather}
\frac{d\mathbf{k}}{d\tau} = - \mathbf{\Gamma}^R \cdot \mathbf{k} \eq{characteristic_traj}
\end{gather}
The resulting ODE for the velocity disturbance along the characteristic trajectories given by equation \refeq{characteristic_traj} is:
\begin{gather}
\frac{\n{d} \hat{\mathbf{u}}}{\n{d}\tau}  = (2\pi i \mathbf{k} \cdot \mathbf{U}) \hat{\mathbf{u}} - (\mathbf{I}-\frac{2 \mathbf{kk}}{k^2}) \cdot (\mathbf{\Gamma}^R)^T \cdot \hat{\mathbf{u}} - 2 (\mathbf{I}-\frac{2 \mathbf{kk}}{k^2}) \cdot \mathbf{W}^T \cdot \hat{\mathbf{u}} - \frac{\mu}{\rho} (2 \pi k)^2 \hat{\mathbf{u}} + \frac{1}{\rho} (\mathbf{I}-\frac{\mathbf{kk}}{k^2}) \cdot \hat{\mathbf{F}} \eq{ODE_vel_dist} 
\end{gather} 
where all the time-dependent quantities are evaluated at the characteristic time $\tau$. The initial condition to equation \refeq{ODE_vel_dist} is $\hat{\bvec{u}}(\bvec{k}_0) = 0$, where $\bvec{k}_0$ is the wave-vector at which a given characteristic trajectory (that ends up at wave-vector $\bvec{k}$ at time $t$) starts. In equations \refeq{NS_dist_FT_transverse} and \refeq{ODE_vel_dist}, $\hat{\mathbf{F}}$ represents the Fourier Transform of the fiber forcing and is related to the fiber force distribution as:
\begin{gather}
\hat{\mathbf{F}}(\mathbf{k},t) = \int_{-1}^{1} \mathbf{f}(s,t)e^{-2 \pi i \mathbf{k} \cdot s \mathbf{p}(t) l} l\n{d}s \eq{fiber_force_FT}
\end{gather}

\subsection{Numerical solution of the governing equation in Fourier space}
As discussed above, we solve equation \refeq{ODE_vel_dist} along the characteristic paths defined by equation \refeq{characteristic_traj} to determine the fluid velocity disturbance in Fourier space. This solution then needs to be matched to the inner solution through the use of the inertial slender body theory. We solve equations \refeq{characteristic_traj}-\refeq{ODE_vel_dist} numerically. However, accurately capturing the logarithmic divergence of the outer solution as the position approaches the line of forces (representing the fiber) requires wave numbers in Fourier space much larger than the maximum of $l^{-1}$ and $\nu^{-1}(|U| + |\Omega l| + |\Gamma l|)$. Therefore, it is wiser to use the observation noted in (\cite{joshi2026inertial}) that the inner and outer solution exhibit the same logarithmic divergence as we approach the line of forces and so they match automatically. We therefore extract from the numerical solution only the non-singular part of the velocity disturbance. This is achieved by subtracting from the numerical solution the singular part of velocity disturbance at each time instant to obtain:
\begin{gather}
\hat{\mathbf{u}}^I (\mathbf{k},t) = \hat{\mathbf{u}} (\mathbf{k},t) - \frac{1}{\mu(2 \pi k)^2} (\mathbf{I}-\frac{\mathbf{kk}}{k^2}) \cdot \hat{\mathbf{F}}(\mathbf{k},t) \eq{uI_hat}
\end{gather}
By taking the inverse Fourier transform of the left-hand side of equation \refeq{uI_hat} numerically using equation \refeq{IFT}, we compute the non-singular part of the velocity disturbance in real space $\mathbf{u}^I(\mathbf{r},t)$. 
This is evaluated at the axial location $s$ of the fiber (i.e., at $\mathbf{r} = s\mathbf{p}l$) and substituted into the inertial slender body theory integral equation (equation \refeq{integral_eqn_SBT}) to obtain the fiber force distribution $\mathbf{f}(s,t)$. As detailed in \cite{joshi2026inertial}, equation \refeq{integral_eqn_SBT} is numerically solved using a finite difference approach. From this, we can evaluate the hydrodynamic force and torque acting on the fiber using the relations below:
\begin{gather}
\mathbf{F}_{\n{hyd}}(t) = - \int_{-1}^{1} \mathbf{f}(s,t) l \n{d}s \eq{net_force_fiber} \\
\mathbf{T}_{\n{hyd}}(t) = - \int_{-1}^{1} (s \mathbf{p}(t) l \times \mathbf{f}(s,t)) l \n{d}s \eq{net_torque_fiber} 
\end{gather}
The negative signs on the right-hand sides of equations \refeq{net_force_fiber} and \refeq{net_torque_fiber} arise since we have defined $\mathbf{f}(s)$ to be the force per unit length exerted by the fiber on the fluid. The translational velocity $\mathbf{U}$ and the rotation rate $\mathbf{\Omega}$ of the fiber may be either imposed or may be calculated from the Newton's equations that govern the particle motion. 
\begin{gather}
\rho_p V_p \frac{\n{d} \mathbf{U}}{\n{d}t} = \mathbf{F}_{\n{hyd}} + \mathbf{F}_{\n{ext.}} + (\rho_p - \rho_f)V_p\mathbf{g} \eq{Newton_vel} \\
\mathbf{I}_p \cdot \frac{\n{d} \mathbf{\Omega}}{\n{d}t} = \mathbf{T}_{\n{hyd}} + \mathbf{T}_{\n{ext.}} \eq{Newton_rot} 
\end{gather}
Here, $\rho_p, V_p$, and $\mathbf{I}_p$ represent the density, volume and the moment of inertia tensor of the fiber and $\mathbf{F}_{\n{ext.}}$ and $\mathbf{T}_{\n{ext.}}$ are any external forces and torques in addition to gravity that may act on the fiber such as those due to electrical or magnetic fields.  For a prolate spheroidal fiber of minor radius $a_0$ and aspect ratio $\kappa$, which is oriented along $\mathbf{p}$, $V_p$ and $\mathbf{I}_p$ are given as:
\begin{gather}
V_p = \frac{4}{3} \pi a_0^3 \kappa, \ \ \
\mathbf{I}_p = \frac{1}{5}\rho_p V_p a_0^2 ((1+\kappa^2)(\mathbf{I} - \mathbf{pp}) + 2 \mathbf{pp})
\end{gather}
On the other hand, for a cylindrical fiber with cross-sectional radius $a_0$ and aspect ratio $\kappa$ oriented along $\bvec{p}$, the corresponding quantities are, 
\begin{gather}
V_p = 2 \pi a_0^3 \kappa, \ \ \
\mathbf{I}_p = \frac{1}{12}\rho_p V_p a_0^2 ((3+4\kappa^2)(\mathbf{I} - \mathbf{pp}) + 6 \mathbf{pp})
\end{gather} 
Since the fluid velocity decays slowly with distance from the fiber, the fiber inertia is often small compared with the inertia of the fluid set in motion by the fiber.  Thus, it may be a good approximation to neglect particle inertia and equate the net force and torque on the fiber to zero, thereby adding a constraint on the fiber force distribution.
\begin{gather}
\mathbf{F}_{\n{hyd}} + \mathbf{F}_{\n{ext.}} + (\rho_p - \rho_f)V_p\mathbf{g} = 0 \implies \int_{-1}^{1} \mathbf{f}(s,t) l \n{d}s = \mathbf{F}_{\n{ext.}} + (\rho_p - \rho_f)V_p\mathbf{g} \eq{zero_net_force} \\
\mathbf{T}_{\n{hyd}} + \mathbf{T}_{\n{ext.}} = 0 \implies \int_{-1}^{1} (s \mathbf{p}(t) l \times \mathbf{f}(s,t)) l \n{d}s = \mathbf{T}_{\n{ext.}} \eq{zero_net_torque} 
\end{gather}
The rotation of the fiber about its axis of symmetry does not induce a net force per unit length on the fiber and incurs more rapidly decaying velocity disturbances than treated in the present approximation.  Thus, we only consider rotations that alter the fiber orientation $\mathbf{p}(t)$, which is specified by the polar angle $\theta(t)$ and the azimuthal angle $\phi(t)$ with respect to an arbitrary and fixed orthogonal coordinate system 123 in the laboratory frame. For example, in a situation where a fiber is rotating in imposed simple shear flow, one can define the 1-, 2- and 3-axis along the flow, gradient and the vorticity directions, respectively. In a planar extensional flow discussed in section 4 in this paper, 1-, 2- and 3-axis refers to the extensional, compressional and neutral directions respectively. The fiber orientation in the 123 coordinate system is therefore,
\begin{gather}
\mathbf{p}(t) = \begin{bmatrix}
\n{sin}(\theta(t))\n{cos}(\phi(t)) \\
\n{sin}(\theta(t))\n{sin}(\phi(t)) \\
\n{cos}(\theta(t))
\end{bmatrix}
\end{gather}
We define a fiber-aligned orthogonal coordinate system $1'2'3'$ with the $1'$-axis along the fiber orientation and the $3'$-axis lying in the 1-2 plane of the aforementioned fixed coordinate system.
\begin{gather}
\mathbf{e}_{1'}(t) = \mathbf{p}(t), \ \ \mathbf{e}_{2'} =
\begin{bmatrix}
\n{sin}(\theta(t) + \frac{\pi}{2})\n{cos}(\phi(t)) \\
\n{sin}(\theta(t) + \frac{\pi}{2})\n{sin}(\phi(t)) \\
\n{cos}(\theta(t) + \frac{\pi}{2})
\end{bmatrix}, \ \ \mathbf{e}_{3'} =
\begin{bmatrix}
- \n{sin}(\phi(t)) \\
\n{cos}(\phi(t)) \\
0
\end{bmatrix}
\end{gather}
From the above, the temporal evolution equations for the fiber orientation can be defined.
\begin{gather}
\frac{\n{d} \mathbf{p}(t)}{\n{d}t} = \dot{\mathbf{p}}(t) = \mathbf{\Omega}(t) \times \mathbf{p}(t) \\
\frac{\n{d} \theta (t)}{\n{d}t} = \dot{p}_2, \ \ \ \frac{\n{d} \phi (t)}{\n{d}t} = \frac{\dot{p}_3}{\n{sin}(\theta(t))} \eq{orientation_derivative}
\end{gather}
Here, $\dot{p}_2$ and $\dot{p}_3$ are the components of $\dot{\mathbf{p}}(t)$ along the $2'$- and $3'$-axes respectively of the fiber-aligned coordinate system. The set of coupled equations \refeq{characteristic_traj}-\refeq{orientation_derivative} and \refeq{integral_eqn_SBT} are solved numerically to determine the fiber translation and rotational dynamics.
\\[6pt]
We use the Crank-Nicholson second order implicit scheme and a fully implicit Euler method respectively to temporally discretize equations \refeq{characteristic_traj} and \refeq{ODE_vel_dist}. Therefore, equations \refeq{characteristic_traj} and \refeq{ODE_vel_dist} become 
\begin{gather}
\frac{\mathbf{k}^{n+1} - \mathbf{k}^n}{\Delta \tau} = \frac{1}{2} ( (- \mathbf{\Gamma}^R \cdot \mathbf{k})^{n+1} + (- \mathbf{\Gamma}^R \cdot \mathbf{k})^n )   \\
\frac{\hat{\mathbf{u}}^{n+1} - \hat{\mathbf{u}}^n}{\Delta \tau} = \mathbf{RHS}^{n+1} 
\end{gather}
where, $\mathbf{RHS}^{n+1}$ denotes the right-hand side of equation \refeq{ODE_vel_dist} evaluated at time step $(n+1)$ along a characteristic trajectory. 

\subsection{Iterative scheme to solve the set of coupled equations for a force-free and torque-free fiber free to move and rotate}
For a simulation with a prescribed fiber velocity and rotation rate or a case with finite fiber inertia, the governing equations simply advance in time. However, for a force-free and torque-free fiber free to move and rotate, we use an iterative scheme at each time step to determine the fiber force distribution, velocity and rotation rate. The first guesses for these at a given time step are obtained by substituting the non-singular part of the velocity disturbance at the previous time step into the slender body theory integral equation \refeq{integral_eqn_SBT}. Next, we compute the integral in equation \refeq{fiber_force_FT} numerically using a middle Riemann sum (mid-point rule) to obtain a guess for $\hat{\mathbf{F}}$ at the current time step.
\begin{gather}
\hat{F_i}(\mathbf{k},t) = \sum_{n} f_i(s_n) e^{-2 \pi i (\mathbf{k} \cdot \mathbf{p}(t) ) l s_n } l \Delta s_n
\end{gather}
Solving equations \refeq{characteristic_traj}, \refeq{ODE_vel_dist} and \refeq{uI_hat} using an updated value of $\hat{\mathbf{F}}$ then leads to a new guess for $\hat{\mathbf{u}}^I$ for the current time step. The inverse Fourier transform (using equation \refeq{IFT}) of this new guess for $\hat{\mathbf{u}}^I$ is then used to determine the updated guesses for fiber force density, fiber velocity and rotation rate using the inertial slender body theory integral equation \refeq{integral_eqn_SBT} and the force-free and torque-free conditions (equations \refeq{zero_net_force} and \refeq{zero_net_torque}) on the fiber. The iterations proceed in this manner at each time step. They are converged when user-defined tolerances for fiber velocity and rotation rate are reached.

\subsection{Numerical inverse Fourier transform of the velocity disturbance}

We evaluate the non-singular part of the velocity disturbance in real space by numerically approximating the inverse Fourier transform in equation \refeq{IFT}. The Fourier-space computational domain is represented by a truncated sphere, with the wave vector expressed in spherical coordinates as
\begin{gather}
    \boldsymbol{k}
    =
    k
    \begin{bmatrix}
        \sin\vartheta_k\cos\varphi_k \\
        \sin\vartheta_k\sin\varphi_k \\
        \cos\vartheta_k
    \end{bmatrix},
\end{gather}
where $k=|\boldsymbol{k}|$, $0\leq\vartheta_k\leq\pi$, and $0\leq\varphi_k<2\pi$. The radial extent and resolution of the domain are chosen such that
\begin{equation}
k_{\max} \gg
\max\left(
\frac{1}{l},
\frac{|\boldsymbol{U}|+|\boldsymbol{\Omega}|l+
|\boldsymbol{\Gamma}|l}{\nu}
\right),
\end{equation}
and
\begin{equation}
k_{\min}\ll\frac{1}{l},
\end{equation}
where $k_{\min}$ denotes the smallest non-zero wave number represented by the numerical grid. These conditions allow our calculation to resolve both the near-fiber flow disturbance and the variations occurring over distances of the order of the fiber length.
\\[6pt] 
While the polar and the azimuthal coordinates are chosen to be uniform, the radial grid may be nonuniform and can be clustered near $k=0$ using a user-specified clustering parameter. This provides increased resolution of the small-wave-number region without requiring uniform refinement of the entire Fourier-space domain.
\\[6pt] 
In spherical coordinates, the inverse transform of the non-singular velocity disturbance is
\begin{align}
\mathbf{u}^{I}(\mathbf{r},t)
={}&
\int_{k_{\min}}^{k_{\max}}
\int_{0}^{\pi}
\int_{0}^{2\pi}
\widehat{\mathbf{u}}^{I}
(k,\vartheta_k,\varphi_k,t)
\exp\left(2\pi i\mathbf{k}\cdot\mathbf{r}\right)
\nonumber\\
&\qquad\qquad\times
k^2\sin\vartheta_k\,
\mathrm{d}\varphi_k\,
\mathrm{d}\vartheta_k\,
\mathrm{d}k .
\end{align}
The three-dimensional integral is evaluated using a tensor-product Simpson quadrature over the radial and angular coordinates. For the nonuniform grid, we use a generalized form of Simpson's one-third rule obtained by integrating a quadratic interpolant over each pair of adjacent grid intervals. The discrete inverse transform may therefore be written as, 
\begin{align}
\mathbf{u}^{I}(\mathbf{r},t)
\approx
\sum_{i=0}^{N_k-1}
\sum_{j=0}^{N_\vartheta-1}
\sum_{m=0}^{N_\varphi-1}
&
w_i^{(k)}
w_j^{(\vartheta)}
w_m^{(\varphi)}
\widehat{\mathbf{u}}^{I}
(k_i,\vartheta_j,\varphi_m,t)
\nonumber\\
&\times
\exp\left(
2\pi i\mathbf{k}_{ijm}\cdot\mathbf{r}
\right)
k_i^2\sin\vartheta_j ,
\end{align}
where $w_i^{(k)}$, $w_j^{(\vartheta)}$, and $w_m^{(\varphi)}$ are the one-dimensional quadrature weights associated with the corresponding grid coordinates. This form permits the use of nonuniform grid spacing, including radial clustering near $k=0$. 
\\[6pt] 
The inverse transform is required only at points along the fiber axis, $\mathbf{r}=sl\mathbf{p}(t)$, because these values of $\mathbf{u}^{I}$ enter the slender-body theory integral equation \refeq{integral_eqn_SBT}. Consequently, the real-space disturbance is evaluated directly at the grid points along the fiber axis rather than on a separate three-dimensional physical-space grid. 
\\[6pt] 
The spherical Fourier grid is decomposed across MPI processes. Each process stores and advances the Fourier-space disturbance on its assigned portion of the grid and evaluates the corresponding local contribution to the inverse transform. The local weighted sums are then combined across MPI processes to obtain $\mathbf{u}^{I}(sl\mathbf{p}(t),t)$ at the fiber axis. Most of the communication between MPI processes therefore occurs during the evaluation of the inverse Fourier transform. 

\subsection{Fiber velocities}

As mentioned above, the fiber translational and rotational velocities $\mathbf{U}$ and $\mathbf{\Omega}$ may be either prescribed in a study of interest, or calculated from equations \refeq{Newton_vel}-\refeq{Newton_rot} if the fiber is free to move under the action of forces and torques acting on it. Moreover, we may also be interested in studying situations where fiber inertia is not considered to be significant, in which case the velocities are determined by the constraints described by equations \refeq{zero_net_force} and \refeq{zero_net_torque} which are solved simultaneously with the integral equation for the force distribution. 
\\[6pt] 
\textbf{Finite fiber inertia:} When including fiber inertia,  the particle motion must satisfy equations \refeq{Newton_vel}-\refeq{Newton_rot} at each time step. These equations are discretized in time using a fully implicit scheme at each time step.
\begin{gather}
\mathbf{U}^{n+1} = \mathbf{U}^{n} + \frac{\Delta t}{\rho_p V_p}  \mathbf{F}_{\n{net}}^{n+1}  \\
\mathbf{\Omega}^{n+1} = \mathbf{\Omega}^{n} + \Delta t \ \mathbf{I}_p^{-1} \cdot  \mathbf{T}_{\n{net}}^{n+1} 
\end{gather}
where,
\begin{align}
\mathbf{F}_{\n{net}}^{n+1} &= \mathbf{F}_{\n{hyd}}^{n+1} + \mathbf{F}_{\n{ext}} + (\rho_p - \rho_f)V_p\mathbf{g} \\
\mathbf{T}_{\n{net}}^{n+1} &= \mathbf{T}_{\n{hyd}}^{n+1} + \mathbf{T}_{\n{ext}}
\end{align}
\textbf{Zero fiber inertia:} For fibers with moderate to high aspect ratios suspended in a fluid, the volume of fluid set into motion by the fiber is much larger than the volume of the fiber itself except at very short times following the initiation of fiber motion. If the density of the fiber is comparable to that of the surrounding fluid, fiber inertia can be neglected in such situations.
\\[6pt]
The force and torque balances then impose additional constraints on the fiber force distribution, given by equations \refeq{zero_net_force} and \refeq{zero_net_torque}, which for each time step can be written as:
\begin{align}
\mathbf{F}_{\n{net}}^{n+1} &= \mathbf{F}_{\n{hyd}}^{n+1} + \mathbf{F}_{\n{ext}} + (\rho_p - \rho_f)V_p\mathbf{g} = 0 \eq{force_balance} \\
\mathbf{T}_{\n{net}}^{n+1} &= \mathbf{T}_{\n{hyd}}^{n+1} + \mathbf{T}_{\n{ext}} = 0 \eq{torque_balance} 
\end{align}
We solve equations for fiber motion together with the discretized integral equation obtained from the inertial slender body theory. This gives us the fiber force distribution, together with the quasi-steady values for fiber translational and angular velocities at each time step. 

\section{Dynamics of a slender fiber freely settling in a quiescent fluid}
\sect{quiescent_settling}

In this section, we will employ our linear-flow SBT formulation to study the effects of finite fluid inertia on the dynamics of a settling fiber that involves two-way coupling between the fluid velocity disturbances due to fiber translation and rotation. At small settling Reynolds numbers $\n{Re}_U$, an approach previously used by \cite{newsom1994dynamics} and more recently by \cite{roy2019inertial} for studying a settling slender fiber involves balancing the inertial torque (according to the weakly inertial slender body theory of \cite{khayat1989inertia}) with the Stokesian resistance to the fiber rotation. This approach yields a quasi-steady fiber rotation rate which is used to evolve the fiber orientation with time. The instantaneous settling velocity is then approximated using the weakly inertial theory of \cite{khayat1989inertia} at the instantaneous fiber orientation. This quasi-steady approach remains accurate only at sufficiently small Reynolds numbers where the fluid velocity disturbances and stresses induced by fiber translation and rotation can be linearly superimposed. 
\begin{figure}
\centering
\includegraphics[width=0.35\textwidth]{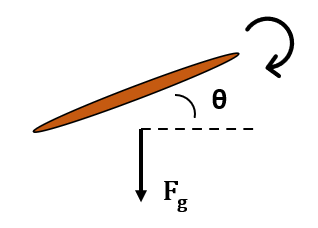}
\caption{ Schematic of a freely suspended fiber settling in a quiescent fluid}
\fig{fiber_settling_schematic} 
\end{figure} 
Even though the rotation rate of a fiber is small, the convection of the fiber-rotation-induced fluid velocity disturbance by the fluid-fiber relative translation at finite settling Reynolds numbers cannot be neglected. In this work, we also propose an improved quasi-steady model incorporating this convective effect, finding it more accurate than the quasi-steady models of \cite{newsom1994dynamics} and \cite{roy2019inertial} when the settling Reynolds number exceeds unity. 
\\[6pt] 
As mentioned in the previous paragraph, we now apply the linear-flow SBT framework derived in the previous section to predict the settling and rotation rates for a slender fiber sedimenting under gravity in a quiescent fluid. For fibers with moderate to high aspect ratios, when the fiber density ($\rho_p$) is comparable with the density ($\rho_f$) of the fluid, one can neglect the inertia of the fiber. This is because the volume $V_p = \frac{4}{3}\pi a_0^2 l$ for a spheroidal fiber is $\cO(\kappa^2)$ smaller than the $\cO(l^3)$ volume of the fluid set into motion by the fiber. Therefore, we will use equations \refeq{force_balance} and \refeq{torque_balance} henceforth to determine the fiber's velocity and rotation rate as they evolve in time. 
\\[6pt] 
A slender fiber released from rest at an angle $ \theta = \theta_i$ with the horizontal is considered. The fiber experiences a force due to gravity and has no net torque (due to fore-aft symmetry). As the fiber sedimentation rate in this case is a function of time and is a result of our calculation, it is not possible to specify the settling Reynolds number $\n{Re}_U$ a priori. Instead, we consider the Archimedes number based on the fiber half-length.
\begin{gather}
Ar = \frac{\rho_f F_g\n{ln}(2 \kappa)}{8 \pi \mu^2}
\end{gather}
where, $\bvec{F}_g = V_p (\rho_p-\rho_f) \bvec{g}$ is the net force of gravity acting on the fiber. Physically, the Archimedes number $Ar$ is approximately the Reynolds number $\n{Re}_U$ that the fiber would have if it was horizontally oriented and experienced a Stokes drag force.
\\[6pt]
As noted in \cite{joshi2026inertial}, a fiber with a fixed orientation experiences an inertial torque when it translates through the fluid at finite $\n{Re}_U$. The freely suspended fiber considered in figure \reffig{fiber_settling_schematic}  rotates towards a horizontal orientation in order to maintain no net hydrodynamic torque. As the fiber is released, its velocity first increases rapidly with time as the force exerted by the fiber accelerates the surrounding fluid during a time period comparable with the time for diffusion of momentum over the fiber half-length, i.e., $\cO(l^2/\nu)$. Thereafter, the fiber velocity passes through a maximum and begins to decrease with time (see figure \reffig{temporal_fiber_dynamics}). The decreasing velocity results from the fact that the horizontally orientated fiber experiences a larger drag force than one that is inclined relative to the direction of the fiber motion. In section \refsect{QSS_approx}, we discuss the two quasi-steady approximations for predicting the motion of a fiber settling in a quiescent fluid. Thereafter, in sections \refsect{temporal_dynamics} and \refsect{transient_QSS_comparison}, we compare the full calculation to these quasi-steady approximations for a range of Archimedes numbers and fiber aspect ratios for a spheroidal fiber. In section \refsect{comparison_with_exp}, the transient calculations and quasi-steady approximations are compared with experimental measurements of \cite{roy2019inertial} for a cylindrical fiber. 

\subsection{Using quasi-steady approximations to determine the fiber settling and rotation rate}
\sect{QSS_approx} 

\subsubsection{Quasi-steady calculation with Stokesian resistance to fiber rotation}
In this quasi-steady approach, we solve two separate problems to evaluate the fluid velocity disturbances due to fiber translation and rotation.
\begin{gather}
\rho \bvec{U} \cdot \nabla \bvec{u}^{\n{trans.}} = - \nabla p^{\n{trans.}} + \mu \nabla^2 \bvec{u}^{\n{trans.}} + \bvec{F}_{\n{fiber}}^{\n{trans.}}(\bvec{r}) \eq{QSS_stokes_trans} \\
- \nabla p^{\n{rot.}} + \mu \nabla^2 \bvec{u}^{\n{rot.}} + \bvec{F}_{\n{fiber}}^{\n{rot.}}(\bvec{r}) = 0 \eq{QSS_stokes_rot} 
\end{gather}
Here, $\bvec{u}^{\n{trans.}}$ and $\bvec{u}^{\n{rot.}}$ denote the fluid velocity disturbances, and $\bvec{F}_{\n{fiber}}^{\n{trans.}}$ and $\bvec{F}_{\n{fiber}}^{\n{rot.}}$ denote the fiber forcing on the fluid, due to fiber translation and rotation respectively. Equations \refeq{QSS_stokes_trans} and \refeq{QSS_stokes_rot} are solved together with the respective continuity equations, which implies $\bvec{u}^{trans.}$ and $\bvec{u}^{rot.}$ are divergence-free. Here, we solve an Oseen flow outer problem for the fiber translation that involves convection of the momentum disturbance by the fluid-fiber relative translation. A Stokes flow problem is solved for the fiber rotation. Therefore, the velocity disturbances due to fiber translation and rotation are completely uncoupled and the inertial torque obtained from the problem involving fiber translation is balanced by the Stokesian resistance to the fiber rotation. This gives us an estimate of the instantaneous fiber rotation rate. This approximation has been used by \cite{roy2019inertial,roy2023orientation} previously. The approximation of pure diffusion of the momentum associated with the fluid velocity disturbance due to fiber rotation is valid when $\n{Re}_U$ and $\n{Re}_{\Omega}$ based on the fiber settling and rotation rate respectively are both small. Henceforth, we will refer to this quasi-steady approximation as QS-1. 

\subsubsection{Quasi-steady calculation with Oseen flow resistance to fiber rotation}
We propose a new quasi-steady approach where we consider the convection of the fiber-rotation-induced fluid velocity disturbance by the fluid-fiber relative translational velocity.
\begin{gather}
\rho \bvec{U} \cdot \nabla \bvec{u}^{\n{net}} = - \nabla p^{\n{net}} + \mu \nabla^2 \bvec{u}^{\n{net}} + \bvec{F}_{\n{fiber}}^{\n{net}}(\bvec{r}) \eq{QSS_oseen} 
\end{gather}
where, $\bvec{u}^{\n{net}}$ is the net fiber-induced fluid velocity disturbance and $\bvec{F}_{\n{fiber}}^{\n{net}}$ is the fiber forcing due to its net relative motion (translation + rotation) on the surrounding fluid. Equation \refeq{QSS_oseen} is solved together with the incompressibility condition $\nabla \cdot \bvec{u}^{net} = 0$. The convective effect of fiber settling on the velocity disturbance in the fluid is significant when $\n{Re}_U$ is $O(1)$ or larger, which means in such situations, this approach should be more accurate than the previous one which involves pure diffusion of the velocity disturbance due to fiber rotation. However, this approach still ignores the convective effect of the fiber rotation on the fluid velocity disturbance, which means it is less accurate than the full transient problem described earlier.
\\[6pt] 
At small to moderate $\n{Re}_U$ for a settling fiber, the fiber rotation rate $\Omega \sim \cO(\frac{\nu}{L^2}\frac{\n{Re}_U^2}{\n{ln}2\kappa})$. The relative magnitudes of convection due to fiber translation and rotation could be estimated by the ratio of fluid velocities (at distances $\cO(L)$ from the fiber) due to fiber translation and rotation.
\begin{gather}
\frac{U}{\Omega L} \sim \cO\left(\frac{\n{ln}(2\kappa)}{\n{Re}_U}\right)
\end{gather}
This means, when $\n{Re}_U \ll \n{ln}(2\kappa)$, the convective effect of the fiber rotation on the fluid momentum disturbance is much smaller than that of the fiber translation. This can also be argued based on the observation noted for steady fiber translation in a quiescent fluid (\cite{joshi2026inertial}) that the non-dimensional torque is approximately two orders of magnitude smaller than the non-dimensional force on the fiber, and so we should expect the fiber rotation rate to be small even when $\n{Re}_U$ is $O(1)$. Henceforth, we will refer to this quasi-steady approximation as QS-2. 

\subsection{Temporal variation of fiber velocities and orientation from the transient and quasi-steady calculations}
\sect{temporal_dynamics}

Figure \reffig{temporal_fiber_dynamics} shows the temporal variation of the Reynolds number ($\n{Re}_U = Ul/\nu$) and the inclination angle ($\theta$) with the horizontal for a spheroidal fiber with aspect ratio 50 for $Ar = 1$ and $Ar = 10$. The fiber is released from rest at $\theta_i = 45^o$. We compare the results of the transient calculations with the quasi-steady predictions. It is evident from the figure that the fiber dynamics are well 
\begin{figure}
\centering
\begin{subfigure}{0.49\textwidth}
  \includegraphics[width=\textwidth]{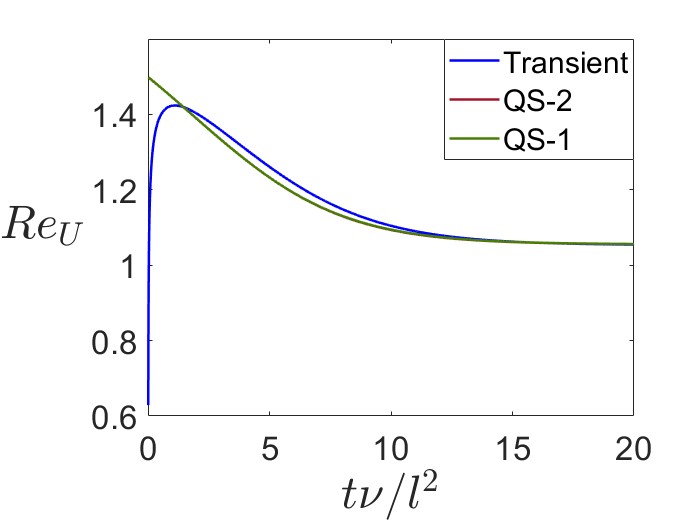}
  \caption{}
  \label{fig:sub1}
\end{subfigure}
\begin{subfigure}{0.49\textwidth}
  \includegraphics[width=\textwidth]{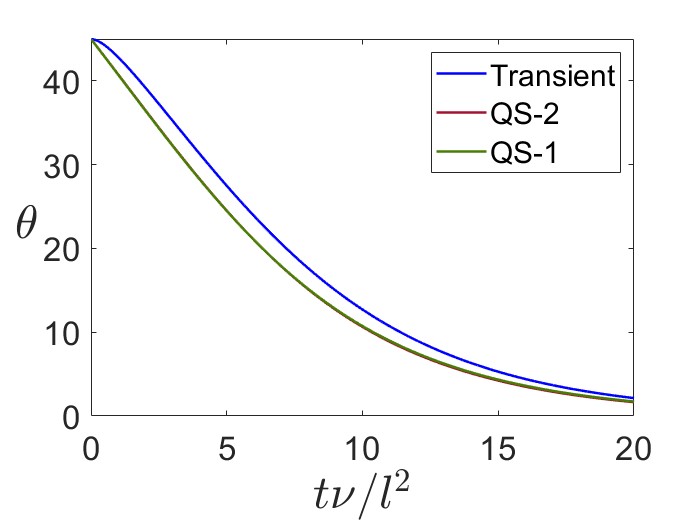}
  \caption{}
  \label{fig:sub2}
\end{subfigure}
\begin{subfigure}{0.49\textwidth}
  \includegraphics[width=\textwidth]{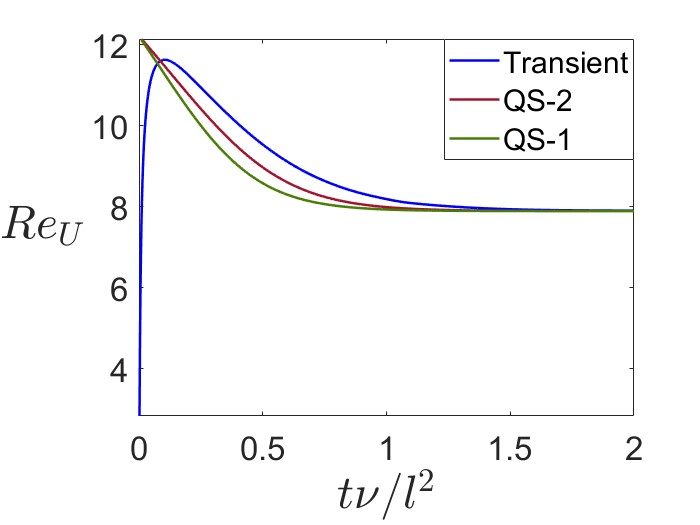}
  \caption{}
  \label{fig:sub3}
\end{subfigure}
\begin{subfigure}{0.49\textwidth}
  \includegraphics[width=\textwidth]{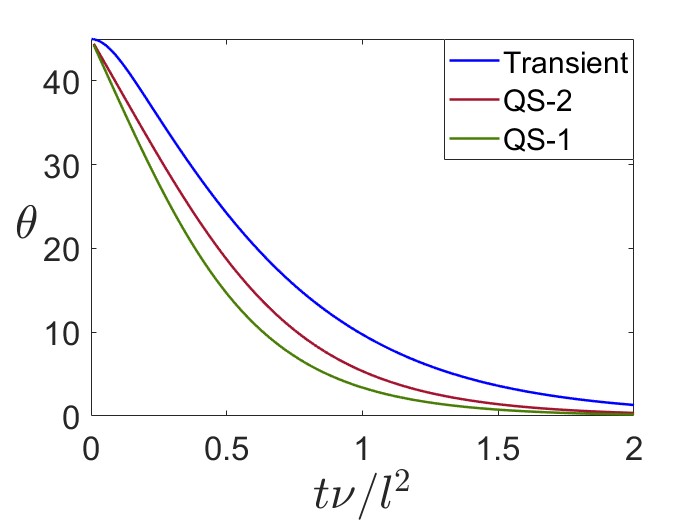}
  \caption{}
  \label{fig:sub4}
\end{subfigure}
\caption{Temporal variation of the Reynolds number ($Re_U$) and the fiber inclination with the horizontal ($\theta$) using the quasi-steady (QS-1 and QS-2) approximations and transient calculations for $\kappa=50$ and $Ar=1$ [figs. (a) and (b)] and $Ar=10$ [figs. (c) and (d)].}
\fig{temporal_fiber_dynamics} 
\end{figure} 
approximated by the quasi-steady results when $Ar$ is 1, but at $Ar=10$, there are clear separations between the curves pertaining to the transient calculations and the quasi-steady predictions. To isolate the effect of the initial transient corresponding to the fluid acceleration by the fiber forcing, we initiate the quasi-steady calculations after the initial transient is complete. The corresponding plots are thus shown in figure \reffig{dynamics_beyond_initial_transient} for $Ar=1$ and $Ar=10$, where the distinction between the results from the transient and quasi-steady calculations is comprehended more clearly. 
\begin{figure}
\centering
\begin{subfigure}{0.49\textwidth}
  \includegraphics[width=\textwidth]{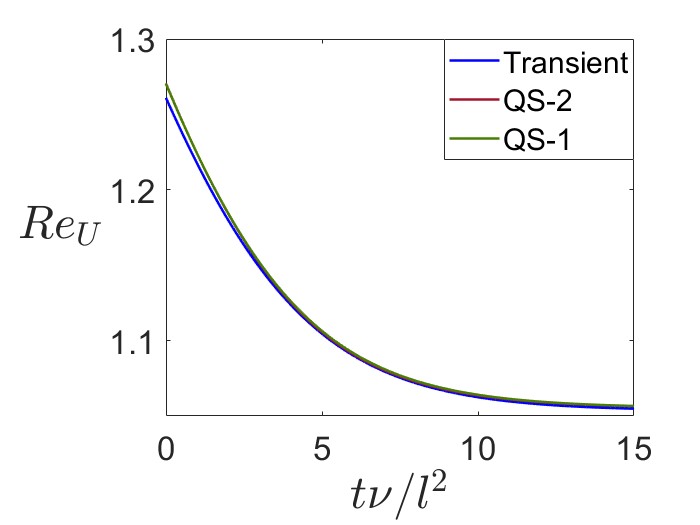}
  \caption{}
  \label{fig:sub1}
\end{subfigure}
\begin{subfigure}{0.49\textwidth}
  \includegraphics[width=\textwidth]{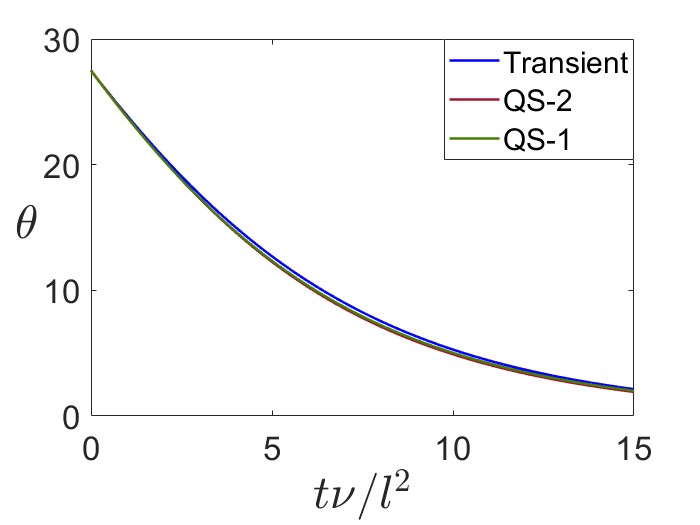}
  \caption{}
  \label{fig:sub2}
\end{subfigure}
\begin{subfigure}{0.49\textwidth}
  \includegraphics[width=\textwidth]{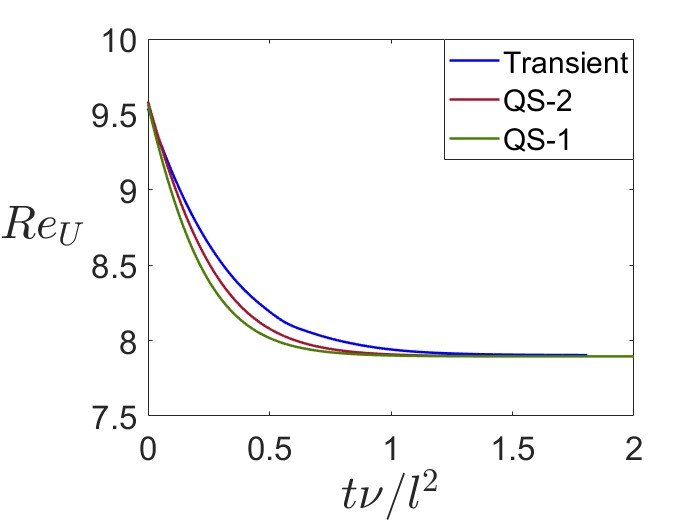}
  \caption{}
  \label{fig:sub3}
\end{subfigure}
\begin{subfigure}{0.49\textwidth}
  \includegraphics[width=\textwidth]{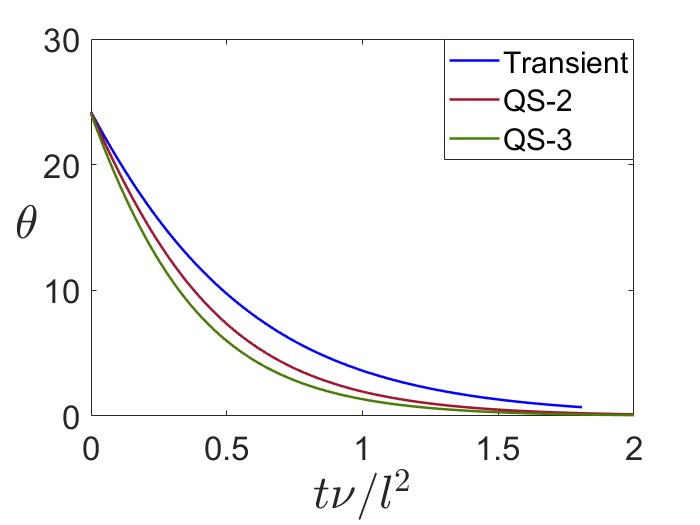}
  \caption{}
  \label{fig:sub4}
\end{subfigure}
\caption{Temporal variation of Reynolds number ($\n{Re}_U$) and the fiber inclination with the horizontal ($\theta$) using the quasi-steady (QS-1 and QS-2) and transient calculations for $Ar=1$ [figs. (a) and (b)] and $Ar=10$ [figs. (c) and (d)]. The quasi-steady (QS) calculations begin after the initial transient is complete.}
\fig{dynamics_beyond_initial_transient}
\end{figure} 
\begin{figure} 
\centering
\begin{subfigure}{0.45\textwidth}
  \includegraphics[width=\textwidth]{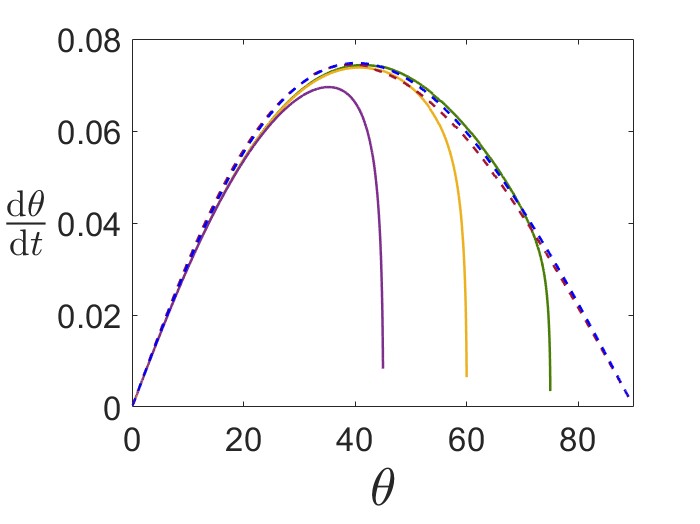}
  \caption{}
  \label{fig:sub1}
\end{subfigure}
\begin{subfigure}{0.45\textwidth}
  \includegraphics[width=\textwidth]{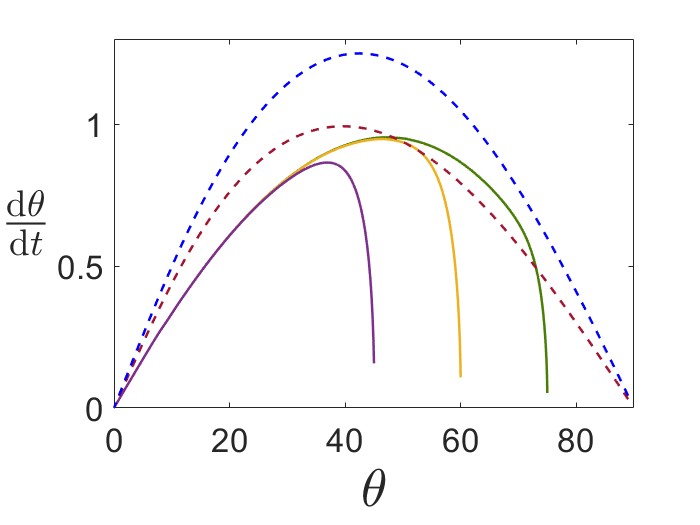}
  \caption{}
  \label{fig:sub2}
\end{subfigure}
\caption{Variation of fiber rotation rate ($\n{d}\theta/\n{d}t$) with the inclination ($\theta$) from the horizontal for (a) $Ar = 1$ and (b) $Ar = 10$. Dashed curves colored blue and red are from the quasi-steady calculations discussed in sections 3.1.1 and 3.1.2 respectively. Solid curves in green, yellow and purple are the results of the transient calculation for fibers with $\theta_i = 45^o$, $60^o$ and $75^o$ respectively. Time ($t$) is scaled with $l^2/\nu$. }
\fig{rot_vs_theta} 
\end{figure} 
\\[6pt] 
The variation of rotation rate for a $\kappa=50$ fiber with the inclination angle ($\theta$) is shown in figure \reffig{rot_vs_theta}. Separate sets of curves for $Ar=1$ and $Ar=10$ are presented in figures (4a) and (4b), respectively. For fibers released from rest at different inclination angles ($\theta_i$) at $t=0$, the curves from the transient calculation collapse into a single curve once the initial transient phase is complete. At $Ar=1$, the fiber rotation rate from the transient calculation (after the initial flow-development phase) matches significantly better with the results from the quasi-steady calculations than at $Ar=10$. %
Additionally, the quasi-steady calculation curves do not overlap at $Ar=10$, unlike at $Ar=1$. This indicates that the approximation of Stokesian resistance to fiber rotation is not valid at $Ar=10$, and the convection of fiber-rotation-induced velocity disturbance by the fluid-fiber relative translation cannot be neglected. 

\subsection{Quantitative comparison between the transient calculation and quasi-steady predictions}
\sect{transient_QSS_comparison} 

In this subsection, we perform a quantitative comparison between the results from the transient and quasi-steady calculations. This is done for a range of values of fiber aspect ratio ($\kappa$) and Archimedes number ($Ar$). 
\begin{figure}
\centering
\begin{subfigure}{0.45\textwidth}
  \includegraphics[width=\textwidth]{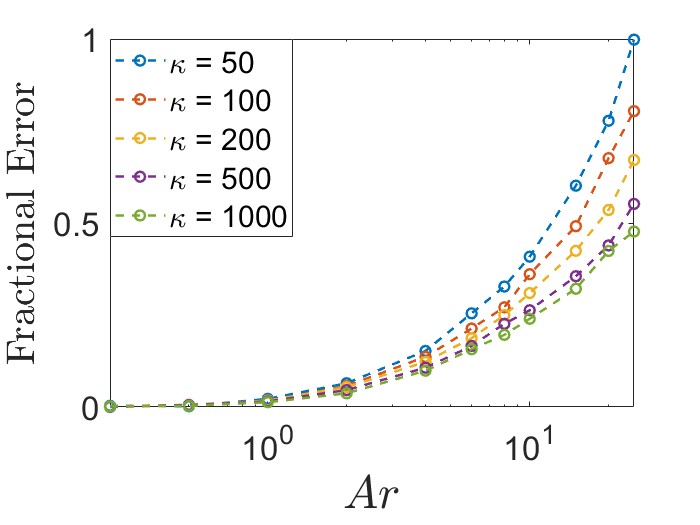}
  \caption{}
  \label{fig:sub1}
\end{subfigure}
\begin{subfigure}{0.45\textwidth}
  \includegraphics[width=\textwidth]{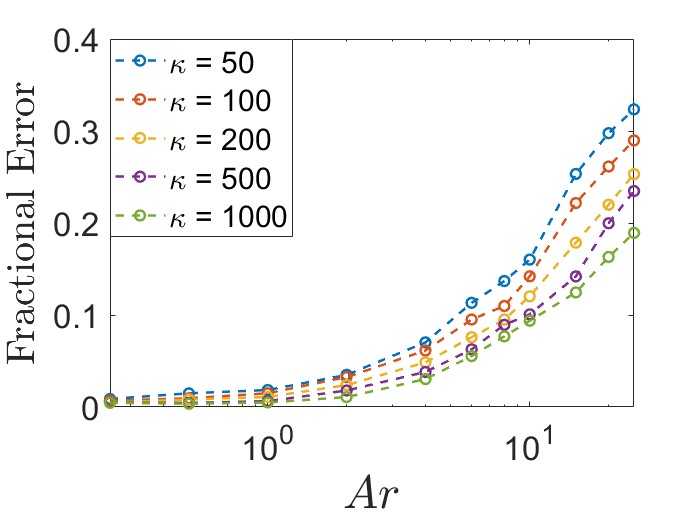}
  \caption{}
  \label{fig:sub2}
\end{subfigure}
\caption{ Variation of the fractional errors (a) $\varepsilon_{QS-1}$ and (b) $\varepsilon_{QS-2}$, defined in equations \refeq{error_QS1} and \refeq{error_QS2} respectively, with Archimedes number ($Ar$) for several fiber aspect ratios ($\kappa$) from 50 through 1000. }
\fig{error_vs_Ar} 
\end{figure} 
\\[6pt] 
A series of simulations are performed for fibers starting from rest and inclined at $75^o$ to the horizontal. Considering the fact that the initial transient is complete long before the fiber rotates to within $60^o$ of the horizontal, we evaluate the area under the $\n{d}\theta/\n{d}t$ vs. $\theta$ plot (as shown in figure \reffig{rot_vs_theta}) between the fiber inclinations $\theta=60^o$ and $\theta=0^o$. We denote the areas corresponding to the quasi-steady calculations with Stokesian resistance to fiber rotation and with the Oseen flow resistance to fiber rotation as $A_{QS-1}$ and $A_{QS-2}$ and that for the transient calculation as  $A_{trans.}$. The fractional errors made by the two quasi-steady calculations,
\begin{gather}
\varepsilon_{QS-1} = \frac{|A_{QS-1}-A_{trans.}|}{A_{trans.}} \eq{error_QS1} \\ 
\varepsilon_{QS-2} = \frac{|A_{QS-2}-A_{trans.}|}{A_{trans.}} \eq{error_QS2} 
\end{gather}
are plotted against $Ar$ for several fiber aspect ratios between 50 and 1000 in figure \reffig{error_vs_Ar}. As expected, the fractional errors increase with $Ar$ and are higher for lower fiber aspect ratio. Besides, the quasi-steady prediction that considers Stokesian resistance to the fiber rotation is far less accurate than the one with the Oseen flow resistance to fiber rotation. 
\begin{figure}
\centering
\includegraphics[width=0.6\textwidth]{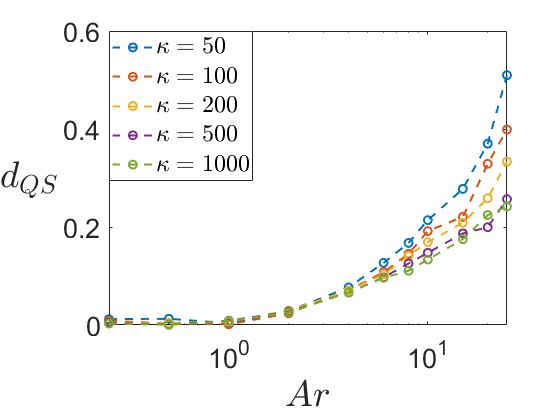}
\caption{Variation of the relative difference $d_{QS}$ defined in equation \refeq{diff_QS} with $Ar$ for several $\kappa$ values from 50 through 1000. }
\fig{diff_QS_vs_Ar} 
\end{figure} 
In fact the convection of momentum disturbance induced by fiber rotation becomes important when $Ar$ exceeds unity irrespective of the fiber aspect ratio. 
\begin{bottomfigure}
\centering
\includegraphics[width=0.58\textwidth]{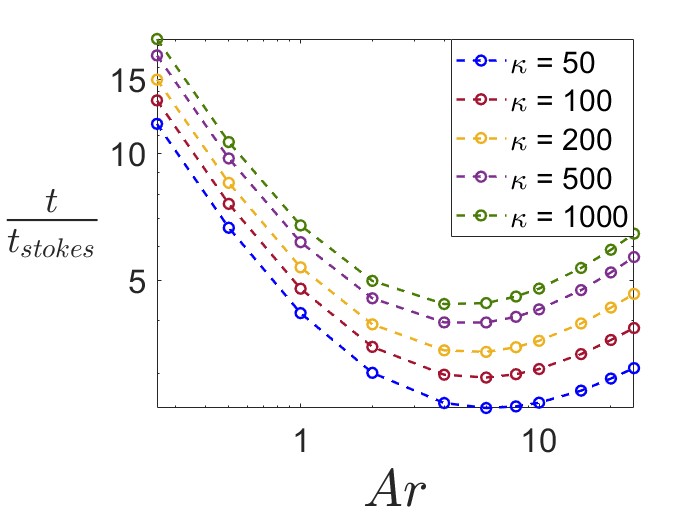}
\caption{Variation of the time taken (scaled with $t_{stokes}$) by the fiber to rotate from $45^o$ to $15^o$ with $Ar$ from the transient calculations.}
\fig{t_rot_vs_Ar}
\end{bottomfigure}
This is illustrated in figure \reffig{diff_QS_vs_Ar} which shows the variation of the relative difference between the areas $A_{QS-1}$ and $A_{QS-2}$ with $Ar$. 
\begin{gather}
d_{QS} = \frac{|A_{QS-2}-A_{QS-1}|}{A_{QS-1}} \eq{diff_QS} 
\end{gather}
It is seen that the relative difference increases sharply as $Ar$ goes beyond $1$ and this happens for all the fiber aspect ratios from $\kappa=50$ to $\kappa=1000$. 
\\[6pt]  
We now consider two more features that characterize the overall transient dynamics of a settling fiber. Firstly, we show the results for the time that a fiber takes to rotate from $\theta=45^o$ to within $\theta=15^o$ of the horizontal. This is done in figure \reffig{t_rot_vs_Ar}, where individual curves are plotted for the variation of the time taken as a function of $Ar$ for five different aspect ratios. In each of these cases, $\theta_i > 45^o$ such that we allow the initial transient to develop before the fiber reaches to within $45^o$ of the horizontal. We find that the time taken scaled with the Stokes time ($t_{stokes}$, which is defined as the fiber half-length divided by the Stokes settling velocity) first decreases with $Ar$ for each $\kappa$ value, reaches a minimum, and then starts to increase. At small $Ar$ and large $\kappa$, the time taken $\sim \cO(\n{ln}(2\kappa)/Ar)$, which is why we see the curves in figure \reffig{t_rot_vs_Ar} starting with a nearly constant slope in the log-log plot at small $Ar$. 
\begin{figure}
\centering
\begin{subfigure}{0.49\textwidth}
  \includegraphics[width=\textwidth]{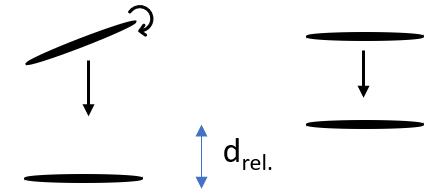}
  \caption{}
  \label{fig:sub1}
\end{subfigure}
\begin{subfigure}{0.49\textwidth}
  \includegraphics[width=\textwidth]{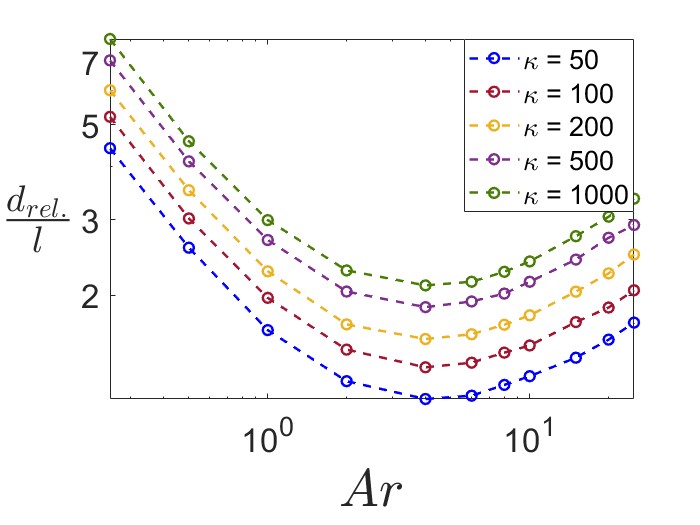}
  \caption{}
  \label{fig:sub2}
\end{subfigure}
\caption{Vertical displacement (scaled with the fiber half-length) relative to a horizontally settling fiber from the transient calculations. (a) schematic illustrating the displacement, (b) the $Ar$-dependence of the displacement for five different $\kappa$ values.}
\fig{vert_disp_vs_Ar} 
\end{figure} 
\\[6pt] 
Secondly, we compare two fibers released at the same horizontal position with one oriented horizontally and the other inclined at $\theta_i$ from horizontal. As the second fiber reaches $\theta=45^o$, we start to measure their relative vertical displacement until both of them are horizontal and settle at the same speed. The $Ar$-dependence of this relative vertical displacement is shown in figure \reffig{vert_disp_vs_Ar}. At small $Ar$ values, this quantity is inversely proportional to $Ar$. However, as $Ar$ increases, it reaches a minimum and then starts to increase. This is similar to the behavior exhibited by the time that the fiber takes to rotate from $45^o$ to within $15^o$ of the horizontal. 
\begin{bottomfigure}
\centering
\begin{subfigure}{0.49\textwidth}
  \includegraphics[width=\textwidth]{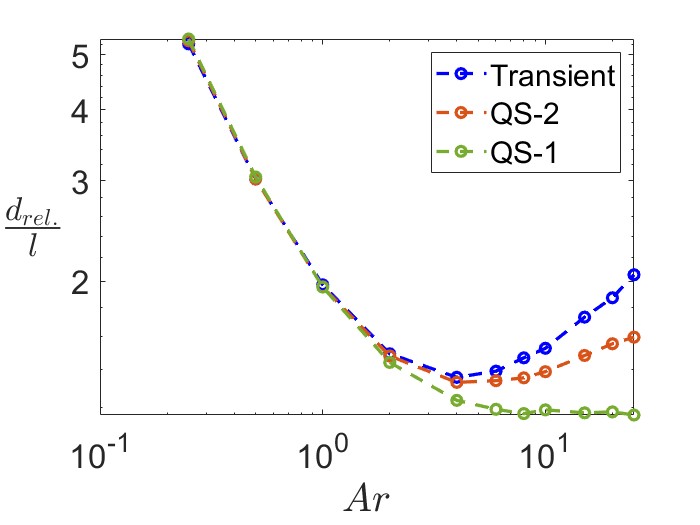}
  \caption{}
  \label{fig:sub2}
\end{subfigure} 
\begin{subfigure}{0.49\textwidth}
  \includegraphics[width=\textwidth]{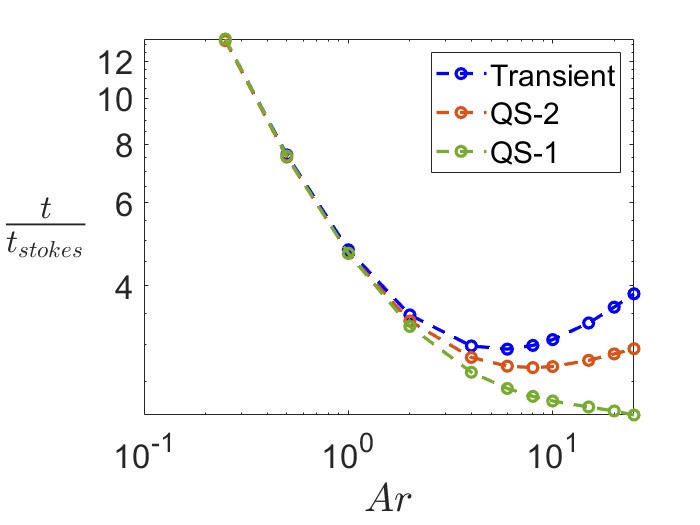}
  \caption{}
  \label{fig:sub1}
\end{subfigure}
\caption{Variation of the (a) vertical displacement (scaled with the fiber half-length) relative to a horizontally settling fiber and (b) the time taken (scaled with $t_{stokes}$) to rotate from $45^0$ to $15^o$ with the horizontal using the transient and the quasi-steady (QS) calculations for a fiber with $\kappa = 100$.} 
\fig{t_rot_vert_disp_comparison}
\end{bottomfigure} 
\\[6pt] 
We also compare results of the transient calculation for the two quantities described above with those of the quasi-steady predictions in figure \reffig{t_rot_vert_disp_comparison} for a fiber with aspect ratio $\kappa=100$. At small $Ar$ values, both these quantities (the time of rotation and the relative vertical displacement to a horizontally settling fiber) are inversely proportional to $Ar$. This behavior is captured by both the quasi-steady and the transient calculations. However, as $Ar$ increases, the curves tend to separate. The quasi-steady calculation QS-1 predicts a decreasing trend for these quantities with increasing $Ar$ whereas the QS-2 approach predicts a smaller rate of increase for these quantities, in contrast to a much higher rate of increase exhibited by the transient calculation. As expected, the quasi-steady calculation corresponding to the Oseen flow resistance to fiber rotation gives a prediction closer to the transient calculation than the one with the Stokesian resistance to the fiber rotation. 
\begin{figure}
\centering
\includegraphics[width=0.55\textwidth]{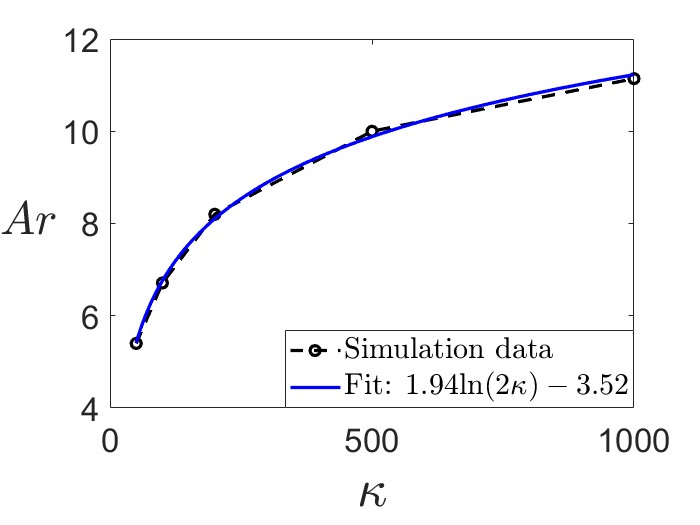}
\caption{Variation of $Ar$ beyond which the errors in the relative vertical displacement from the quasi-steady prediction QS-2 is more than $10\%$} 
\fig{Ar_crit_vs_kappa} 
\end{figure} 
\\[6pt]   
As we discussed in section (3.1.2), the ratio of convective effects due to fiber rotation and translation is of the order of $Ar/\n{ln}(2\kappa)$ for small to moderate $Ar$. This is also manifested in the increase in the fractional error $\varepsilon_{QS-1}$ defined in equation \refeq{error_QS1} with an increase in $Ar$ and a decrease in $\kappa$ (see figure \reffig{error_vs_Ar}). The corresponding error in the relative vertical displacement ($d_{rel.}$) also behaves in the same way as we change the Archimedes number and the fiber aspect ratio. This indicates that the convection induced by relative rotation between the fiber and the fluid should become important when $Ar > c_1 \n{ln}(2\kappa) + c_2 $ ($c_1$ and $c_2$ being numerical constants). This is illustrated in figure \reffig{Ar_crit_vs_kappa}, where the variation of the critical $Ar$ beyond which the error in the result from the quasi-steady prediction QS-2 (with Oseen flow resistance to the fiber rotation) for $d_{rel.}$ exceed $10\%$ when compared to the transient calculations. We fit the curve in figure \reffig{Ar_crit_vs_kappa} using the aforementioned logarithmic relationship to find $c_1 = 1.94$ and $c_2 = -3.52$. On the other hand, as depicted in figure \reffig{diff_QS_vs_Ar}, the quasi-steady prediction (QS-2) that considers momentum convection due to the relative fiber-fluid translation is more accurate than the one (QS-1) that only accounts for the Stokesian resistance to the fiber rotation when $Ar$ is greater than 1 irrespective of the fiber aspect ratio. These metrics serve as informing tools on the relative effects of the convection of the fluid velocity disturbances due to the fiber translation and rotation as it settles in a quiescent fluid.

\subsection{Comparison of the fiber settling and rotation rates with experiments}
\sect{comparison_with_exp} 

In this section, we present a comparative analysis of the settling and rotational velocities obtained from our transient linear-flow SBT and the quasi-steady predictions of sections 3.1.1 and 3.1.2, alongside experimental measurements reported by \cite{roy2019inertial} for cylindrical fibers. 
\begin{figure}
\centering
\includegraphics[width=0.42\textwidth]{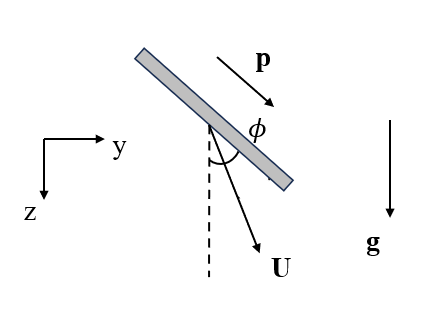}
\caption{Schematic of a freely settling cylindrical fiber}
\fig{settling_cylinder_schematic} 
\end{figure}
\\[6pt] 
Figure \reffig{comparison_Roy_trans_vel} presents the sedimentation and the drift rates for cylindrical fibers with aspect ratios $\kappa = 20$ and $\kappa = 100$, as reported in the experiments by \cite{roy2019inertial}. The settling Reynolds numbers, based on fiber half-length, are approximately 1.6 and 8.6 for the aspect ratio $\kappa = 20$ and $\kappa = 100$ fibers, respectively. Since the characteristic Reynolds numbers $\n{Re}_D$ based on the fiber diameter do not exceed 0.17 for these cases, fluid inertia in the inner region may be neglected. Therefore, we use a Stokes flow inner solution (with $\eta_{\perp} = 1$ and $\eta_{\parallel} = 0.5$) in our linear-flow SBT to perform the comparison. 
\begin{figure}
\centering
\begin{subfigure}{0.45\textwidth}
  \includegraphics[width=\textwidth]{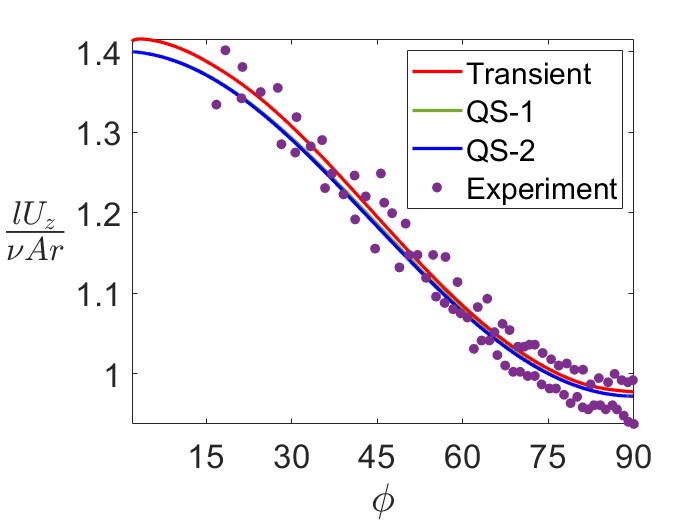}
  \caption{}
  \label{fig:sub1}
\end{subfigure}
\begin{subfigure}{0.45\textwidth}
  \includegraphics[width=\textwidth]{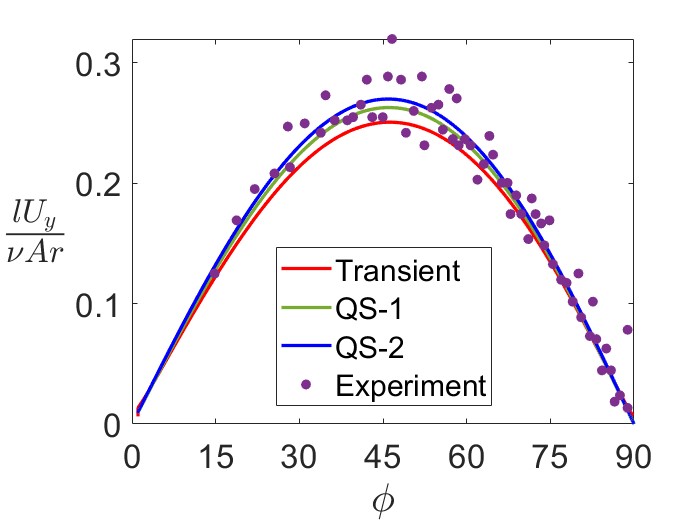}
  \caption{}
  \label{fig:sub2}
\end{subfigure}
\begin{subfigure}{0.45\textwidth}
  \includegraphics[width=\textwidth]{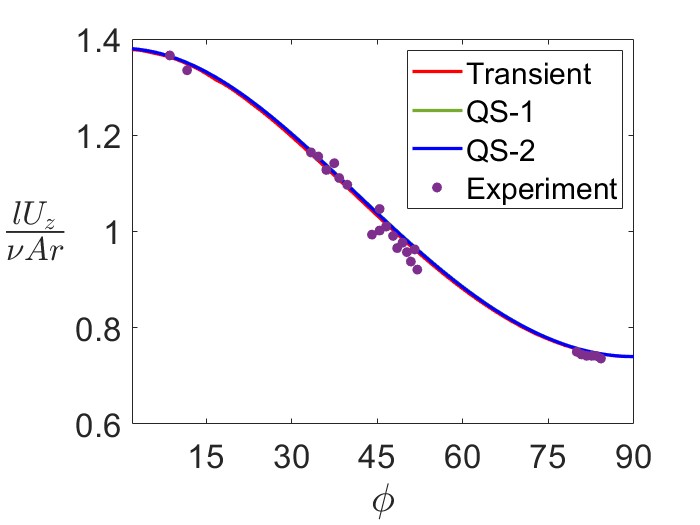}
  \caption{}
  \label{fig:sub3}
\end{subfigure}
\begin{subfigure}{0.45\textwidth}
  \includegraphics[width=\textwidth]{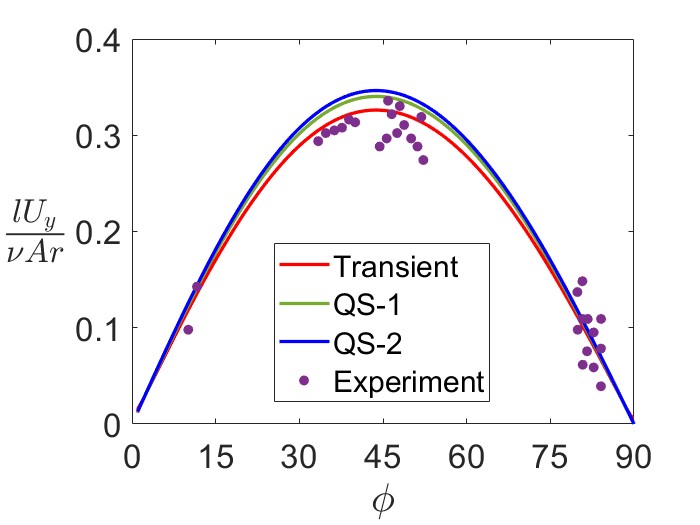}
  \caption{}
  \label{fig:sub4}
\end{subfigure}
\caption{Variation of the vertical settling speed (scaled with $\nu Ar/l$) [(a) and (c)] and the horizontal drift velocity (scaled with $\nu Ar/l$) [(b) and (d)] as a function of the fiber inclination $\phi$ from vertical (see figure \reffig{settling_cylinder_schematic}) for a cylindrical fiber in the experiments of \cite{roy2019inertial} and the transient simulations from our linear-flow SBT and the quasi-steady predictions of sections 3.1.1 and 3.1.2. Panels (a) and (b) are for $\kappa = 20$, while (c) and (d) are for $\kappa = 100$.}  
\fig{comparison_Roy_trans_vel} 
\end{figure} 
\\[6pt] 
Our comparison shows that the sedimentation rate and the horizontal drift velocity are reasonably well captured by both our transient linear-flow SBT calculation and the two quasi-steady approximations. However, the behavior of the rotation rate, for which the comparison is presented in figure \reffig{comparison_Roy_rot_rate}, reveals important distinctions. Specifically, the quasi-steady approach QS-1, which uses Stokesian resistance to fiber rotation, tends to over-predict the angular velocity slightly at Reynolds number of 1.6 (for $\kappa = 20$) and more significantly at Reynolds number of 8.6 (for $\kappa = 100$). In contrast, the quasi-steady approach QS-2, based on Oseen flow resistance to fiber rotation, and the full transient calculation exhibit good agreement with the experimental measurements for both cases. These results highlight the importance of the convective transport of fluid momentum disturbance due to the relative translation between the fiber and the fluid, which becomes significant once the settling Reynolds number based on the fiber length exceeds unity, regardless of the fiber aspect ratio. It is to be noted here that \cite{roy2019inertial} provide results for the quasi-steady torque based on the QS-1 approximation from which we can infer their measured angular velocities. 
\begin{figure}
\centering
\begin{subfigure}{0.45\textwidth}
  \includegraphics[width=\textwidth]{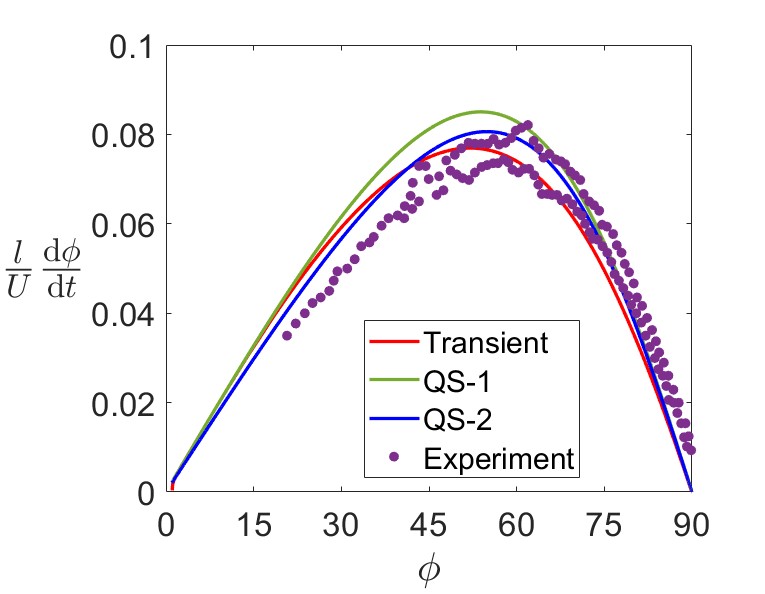}
  \caption{}
  \label{fig:sub1}
\end{subfigure}
\begin{subfigure}{0.45\textwidth}
  \includegraphics[width=\textwidth]{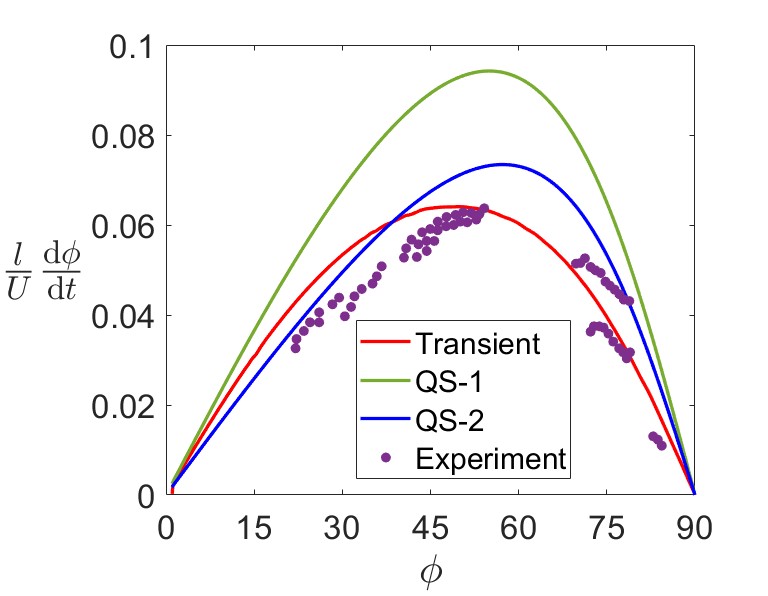}
  \caption{}
  \label{fig:sub2}
\end{subfigure}
\caption{Variation of the rotation rate (scaled with $U/l$) as a function of the fiber inclination $\phi$ from vertical (see figure \reffig{settling_cylinder_schematic}) for cylindrical fibers with (a) $\kappa = 20$ and (b) $\kappa = 100$ in the experiments of \cite{roy2019inertial} and the transient simulations from our linear-flow SBT and the quasi-steady predictions of sections 3.1.1 and 3.1.2.} 
\fig{comparison_Roy_rot_rate} 
\end{figure}

\section{Fiber rotating in a planar extensional flow} 
\sect{planar_extension} 

In this section, we use the linear-flow SBT formulation to study the orientation dynamics of a prolate-spheroidal slender fiber rotating in planar extensional flow. The imposed flow is given by, 
\begin{gather}
\bvec{u}^{\infty} = \bvec{E} \cdot \bvec{r}, \ \ \ \bvec{E} = E (\bvec{e}_1 \bvec{e}_1 - \bvec{e}_2 \bvec{e}_2 ) 
\end{gather}
where, the $1$-axis is the extensional direction, $2$-axis is the compressional direction, and the $3$-axis represents the neutral direction. The Stokes-flow orientation dynamics of axisymmetric particles in linear flows originate with Jeffery’s classical theory for ellipsoidal particles (\cite{jeffery1922motion}). We define $\Theta$ as the polar angle between the fiber axis and the neutral direction, and $\phi_{ext}$ as the azimuthal angle of the projection of $\mathbf{p}$ onto the extensional plane, measured from the extensional axis. Then the fiber rotation rate from \cite{jeffery1922motion} is given by, 
\begin{gather}
\dot{\Theta}^J = \frac{E}{2} \ \n{sin}2\Theta \ \n{cos} 2\phi_{ext} \eq{theta_dot_jeff} \\
\dot{\phi}_{ext}^J = -E \ \n{sin}2\phi_{ext} \eq{phi_dot_jeff} 
\end{gather} 
The above equations indicate that all fiber trajectories, not lying in the compressional-neutral plane, end up at the extensional axis which acts as a stable node. The compressional axis is an unstable node, and the neutral direction is a saddle point with its stable manifold lying in the compressional-neutral plane. In contrast to simple shear, there is no continuous family of closed Jeffery orbits; instead, all fibers rotate monotonically toward the extensional direction. This makes the extensional-flow problem a useful complement to simple shear: rather than asking how fluid inertia breaks an orbit degeneracy, here the central question is how fluid inertia modifies the magnitude and angular dependence of the rate of alignment. 
\\[6pt] 
For small but finite $\n{Re}_E$ ($\n{Re}_E = El^2/\nu$, where $E$ denotes the rate of extension of the ambient straining flow), the Stokes equations cease to provide a uniformly valid description of the fiber-induced flow disturbance in an unbounded domain. Because the leading order Stokes disturbance decays only algebraically, convection of momentum eventually becomes comparable to viscous diffusion at distances much larger than the fiber length. In an extensional flow, this inertial screening distance scales as $l\n{Re}_E^{-1/2}$, analogous to the Saffman length in simple shear flow. Nevertheless, in the limit $\n{Re}_E \ll 1$, the dominant contribution to the hydrodynamic torque, and hence the $O(\n{Re}_E)$ correction to the fiber angular velocity, arises from the region at distances $r = O(l)$ from the fiber. 
This indicates that the leading-order inertial correction $\dot{\mathbf{p}}^{LO}$ to the fiber orientation dynamics in extensional flow can be obtained by considering the inertial perturbations to the Stokes flow problem without matching to fiber-induced velocity disturbances in the outer region. The correction is therefore $O(\n{Re}_E)$ and quadratic in the imposed strain-rate tensor $\mathbf{E}$. The general form of this correction, obtained using tensorial analysis together with the constraint that the fiber orientation remains a unit vector, is consistent with the weak-inertia orientation equations derived by \cite{marath2018inertial} for spheroids in planar linear flows. In particular, their equations (6.1) and (6.2), when specialized to planar extensional flow, yield the same angular dependence as the following tensorial expression, 
\begin{gather}
\dot{\bvec{p}}^{LO} = \lambda_1 (\bvec{I}-\bvec{pp})\cdot \bvec{E} \cdot (\bvec{E}\cdot \bvec{p}) + \lambda_2 (\bvec{p}\cdot \bvec{E} \cdot \bvec{p})(\bvec{I}-\bvec{pp}) \cdot (\bvec{E} \cdot \bvec{p}) 
\end{gather} 
where $\lambda_1$ and $\lambda_2$ are constants for a prolate spheroidal fiber. This gives, 
\begin{gather}
\dot{\Theta}^{LO} = \n{Re}_E E \ \n{sin}\Theta \ \n{cos}\Theta (\lambda_1 + \lambda_2 \n{sin}^2 \Theta \ \n{cos}^2 2\phi_{ext} ) \eq{theta_dot_loc} \\ 
\dot{\phi}_{ext}^{LO} = -\frac{\lambda_2}{2} \n{Re}_E E \ \n{sin}^2 \Theta \ \n{sin} 4\phi_{ext} \eq{phi_dot_loc} 
\end{gather} 
Previous studies of weak fluid inertia have established that inertia modifies the orientation dynamics of spheroidal particles in linear flows. In particular, \cite{marath2018inertial} showed that the leading-order inertial correction at $O(\n{Re}_E)$ in planar linear flows can be determined using a regular perturbation of the Stokes flow problem. Related studies of anisotropic particles in a simple shear flow have shown that even weak inertia can qualitatively alter classical Jeffery dynamics by producing slow drift across closed Stokesian orbits (\cite{subramanian2005inertial,dabade2016effect}). 
\\[6pt] 
However, the studies described in the preceding paragraph are restricted to infinitesimally small fluid inertia and only determine the $O(\n{Re}_E)$ correction to the fiber rotation rate en route to the stable extensional axis. On the other hand, a description of fiber dynamics at moderate but finite $\n{Re}_E$ values based on a finite-inertia slender-body formulation remains lacking, particularly one that retains both the convection of the disturbance field by the fiber-fluid net relative linear flow and the transient response of the fluid on the fiber length scale. 
\\[6pt] 
The objective of the present section is therefore not to recover the known stable alignment along the extensional axis, but to understand how fluid inertia affects the fiber rotation rate en route to this stable orientation. We compute the angular velocity of a slender fiber in planar extension using our linear-flow SBT framework. We will only qualitatively discuss trajectories that begin outside the extensional plane, before moving on to discuss quantitatively how fluid inertia modifies the angular velocity for fibers that are confined to the extensional plane. We will also compare the results at small $\n{Re}_E$ from the linear-flow SBT to the $O(\n{Re}_E)$ predictions from equations \refeq{theta_dot_loc}-\refeq{phi_dot_loc}. 

\subsection{Fiber trajectories outside the extensional plane}

Figure \reffig{traj_proj_ReE_10_phi5} compares the finite-inertia and Stokes-limit orientation trajectories for a $\kappa = 100$ fiber released very close ($0.1^\circ$ away) to the compressional-neutral plane and at an angle of $5^\circ$ away from the compressional axis. The value of $\n{Re}_E$ is 10. In both cases, the fiber ultimately rotates toward the extensional axis, corresponding to $p_1\to 1$ and $p_2,p_3\to 0$. However, finite fluid inertia produces a modest but systematic deviation from the Stokes trajectory during the intermediate stages of the motion.
\begin{figure}
\centering
\includegraphics[width=0.55\textwidth]{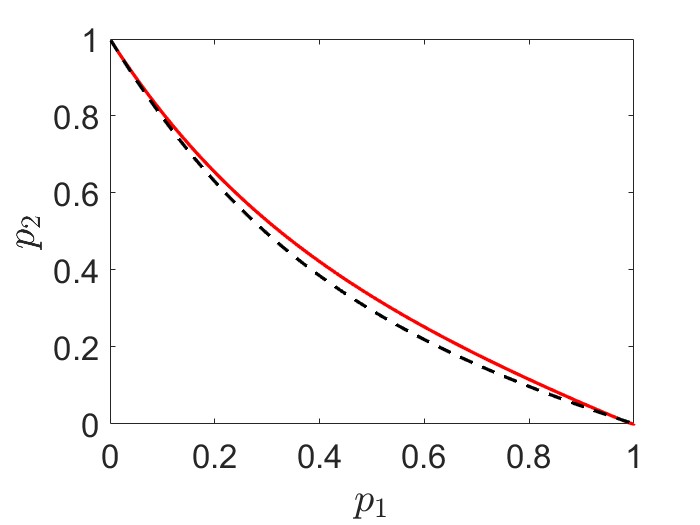} 
\caption{Projection of the fiber-orientation trajectory onto the 1-2 plane in planar extensional flow for $\kappa = 100$ and $\n{Re}_E = 10$. The 1-, 2-, and 3-axes denote the extensional, compressional and neutral directions, respectively. The fiber is released $0.1^\circ$ away from the compressional-neutral plane and $5^\circ$ away from the compressional axis. The red solid line is the finite-inertia trajectory predicted by the linear-flow SBT, and the black dashed line is the corresponding Stokes-limit Jeffery trajectory.} 
\fig{traj_proj_ReE_10_phi5} 
\end{figure} 
Since the compressional-neutral plane corresponds to $p_1=0$, the $p_1$-$p_2$ projection shows the departure of the fiber from this plane as it aligns with the extensional axis. In this projection, the origin corresponds to $p_1 = p_2 = 0$, or equivalently to alignment with the neutral direction. The Jeffery trajectory passes closer to this origin than the finite-inertia trajectory, indicating that, in the presence of inertia, the fiber does not come as close to the neutral direction as it does without inertia. 
Thus finite fluid inertia produces an additional torque on the fiber that suppresses its rotation towards the neutral direction during its transient alignment. 
\begin{figure} 
\centering
\begin{subfigure}{0.45\textwidth}
  \includegraphics[width=\textwidth]{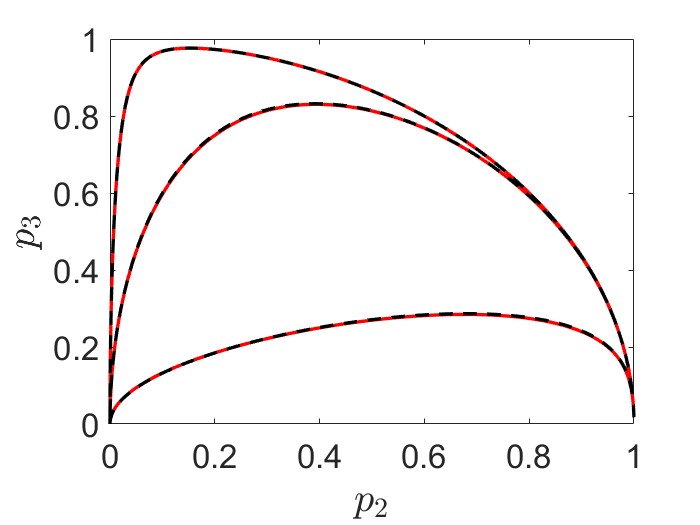}
  \caption{}
  \label{fig:sub1}
\end{subfigure}
\begin{subfigure}{0.45\textwidth}
  \includegraphics[width=\textwidth]{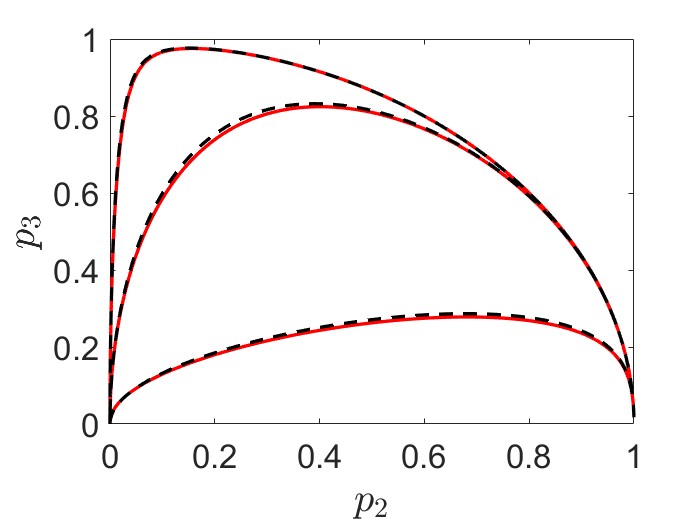}
  \caption{}
  \label{fig:sub2}
\end{subfigure}
\begin{subfigure}{0.45\textwidth}
  \includegraphics[width=\textwidth]{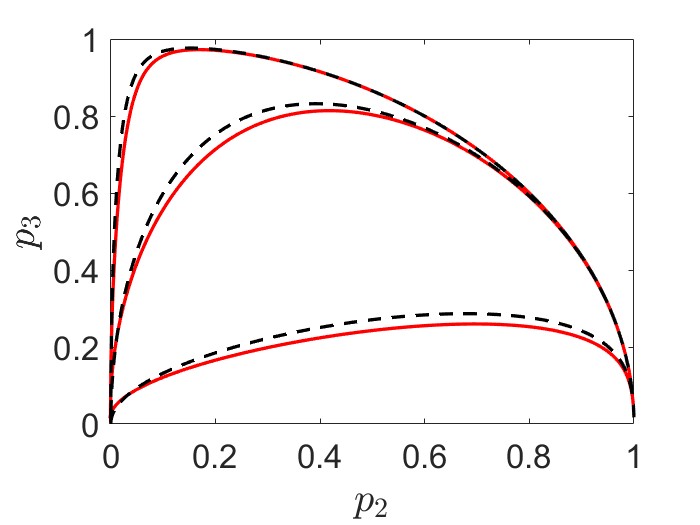}
  \caption{}
  \label{fig:sub2}
\end{subfigure} 
\caption{Projections of the orientation trajectory of a $\kappa = 100$ fiber on to the compressional-neutral plane in planar extensional flow for (a) $\n{Re}_E = 0.1$, (b) $\n{Re}_E = 1$ and (c) $\n{Re}_E = 10$. The fiber is released $0.1^\circ$ away from the compressional-neutral plane and from top to bottom at $1^\circ$, $5^\circ$ and $15^\circ$ away from the compressional axis. The red solid line is the finite-inertia trajectory predicted by the linear-flow SBT, and the black dashed line is the corresponding Stokes-limit Jeffery trajectory. }
\fig{traj_proj_multiple_ReE_phi} 
\end{figure} 
The projections of fiber trajectories on to the compressional-neutral plane for three different $\n{Re}_E$ values and three different starting orientations are shown in figure \reffig{traj_proj_multiple_ReE_phi}. As expected, we observe that the deviations from the Jeffery trajectories increase with increasing $\n{Re}_E$. 
\\[6pt] 
The fluid inertia driven trajectory modification seen here is geometrically analogous to the effect described by \cite{koch1990average} for planar extension in a semi-dilute fiber suspension, where hydrodynamic interactions increase the rate of alignment with the extensional axis, leaving less time for motion within the compressional-neutral plane and causing the fiber trajectory to approach the neutral direction less closely than the corresponding Jeffery trajectory. 

\subsection{Fiber trajectories confined to the extensional plane}

We now consider the rotational dynamics of a slender fiber confined to the extensional plane of the imposed planar extensional flow. Unlike in the Stokes limit, the instantaneous angular velocity at finite $\n{Re}_E$ can depend not only on the current fiber orientation but also on time through the prior evolution of the fluid velocity disturbance. To investigate this dependence, figure \reffig{dphi_dt_vs_IC} shows the variation of $\dot{\phi}_{ext}/E$ with $\phi_{ext}$ for a $\kappa = 100$ fiber released from different initial orientations in the extensional plane, at $\n{Re}_E = 0.1$, $1$, and $10$.
\\[6pt] 
\begin{figure} 
\centering
\begin{subfigure}{0.32\textwidth}
  \includegraphics[width=\textwidth]{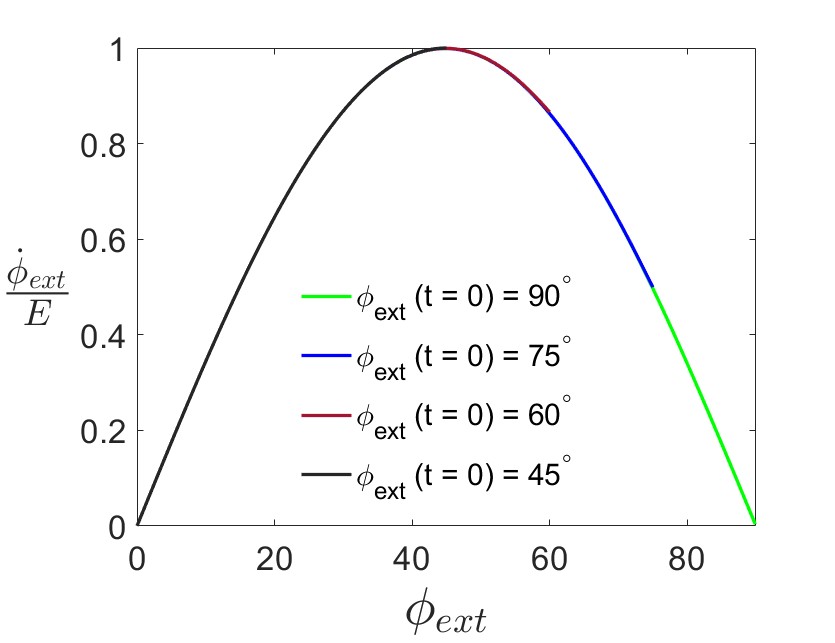}
  \caption{}
  \label{fig:sub1}
\end{subfigure}
\begin{subfigure}{0.32\textwidth}
  \includegraphics[width=\textwidth]{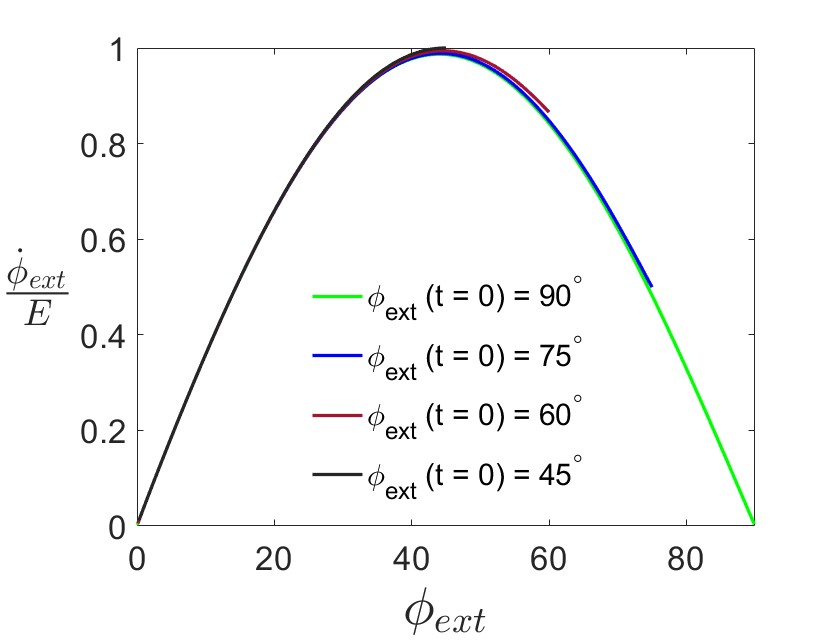}
  \caption{}
  \label{fig:sub2}
\end{subfigure}
\begin{subfigure}{0.32\textwidth}
  \includegraphics[width=\textwidth]{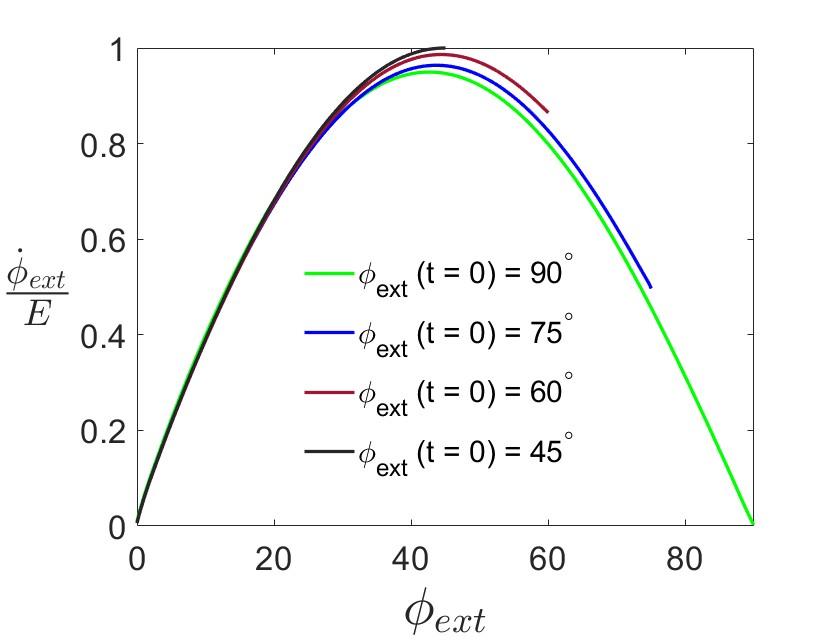}
  \caption{}
  \label{fig:sub2}
\end{subfigure} 
\caption{Variation of $\dot{\phi}_{ext}/E$ with $\phi_{ext}$ for a $\kappa = 100$ fiber released from different initial orientations in the extensional plane, for (a) $\n{Re}_E = 0.1$, (b) $\n{Re}_E = 1$, and (c) $\n{Re}_E = 10$. The initial orientations are $\phi_{ext}(t=0) = 45^\circ$, $60^\circ$, $75^\circ$, and $90^\circ$. The dependence of the angular velocity on the initial orientation becomes more pronounced with increasing $\n{Re}_E$. }
\fig{dphi_dt_vs_IC} 
\end{figure} 
At $\n{Re}_E = 10$, the angular-velocity curves corresponding to different initial orientations exhibit noticeable differences over a range of $\phi_{ext}$, indicating that the rotation rate retains a dependence on the prior orientation history. These differences become smaller at $\n{Re}_E = 1$, and the curves nearly collapse at $\n{Re}_E = 0.1$. Thus, the dependence of the angular velocity on the initial orientation weakens as $\n{Re}_E$ decreases, suggesting that the rotational dynamics can be approximated by a quasi-steady angular-velocity relation in the weak-inertia limit.
\\[6pt] 
The observation noted in the previous paragraph is particularly relevant to our quantitative comparison with the leading-order inertial corrections predicted by equations \refeq{theta_dot_loc}-\refeq{phi_dot_loc}, presented later in this section, which is restricted to $\n{Re}_E < 0.1$. The near-collapse of the angular-velocity curves at $\n{Re}_E = 0.1$ suggests that the rotational dynamics are approximately quasi-steady in this regime. At larger $\n{Re}_E$, however, we do not assume that the angular velocity is uniquely determined by the instantaneous fiber orientation. Instead, in the following analysis, we consider a fiber released from rest at a prescribed initial orientation close to the compressional axis. 
For a fiber released sufficiently close to the unstable compressional axis, the initial rotation rate is small, as indicated by the Stokes-limit relation $\dot{\phi}_{ext}=-E\sin(2\phi_{ext})$. Consequently, the fiber remains close to its initial orientation for a relatively long time, allowing the fluid velocity disturbance to develop before the fiber undergoes significant rotation. We therefore expect the subsequent angular-velocity curve to become progressively less sensitive to the precise initial deviation $\pi/2-\phi_{ext,0}$ as this deviation approaches zero. Therefore, in the subsequent analysis, $\dot{\phi}_{ext}(\phi_{ext})$ characterizes any fiber released close to the extensional axis independent of the small deviation from the unstable equilibrium point.

\subsubsection{Inertial distortion of the Stokes angular velocity law}

In the Stokes flow limit, a fiber confined to the extensional plane satisfies equation \refeq{phi_dot_jeff}, so that the extensional axis is stable and the compressional axis is unstable. For a fore-aft symmetric fiber, the orientations $\bvec{p}$ and $-\bvec{p}$ are physically equivalent. Consequently, the angular-velocity law is periodic under $\phi_{ext} \rightarrow \phi_{ext} + \pi$. In addition, the extensional and compressional axes are equilibrium orientations, so that $\dot{\phi}_{ext} = 0$ at $\phi_{ext} = 0$ and $\phi_{ext} = \pi/2$ (see figure \reffig{schematic_fiber_planar_extension}). The angular-velocity curve along the prescribed rotational trajectory can therefore be represented by the Fourier sine series. Since the functions $\sin(2m\phi_{ext})$, for positive integers $m$, form a complete orthogonal basis on $[0,\pi/2]$, the Fourier sine series provides a representation of the full angular dependence of the rotation rate along the specified trajectory.
\begin{gather}
-\frac{\dot{\phi}_{ext}}{E} = f(\phi_{ext}) = \sum_{m=1}^{\infty} a_m (\n{Re}_E,\kappa) \n{sin}(2m\phi_{ext}) \eq{sine_expansion}
\end{gather}
In the Stokes limit, $a_1 \rightarrow 1$ and $a_{m \ge 2} \rightarrow 0$. At finite $\n{Re}_E$, the emergence of higher harmonics provides a compact reduced-order description of how fluid inertia changes the approach to the alignment with the stable extensional axis. 
\begin{figure}
\centering
\includegraphics[width=0.4\textwidth]{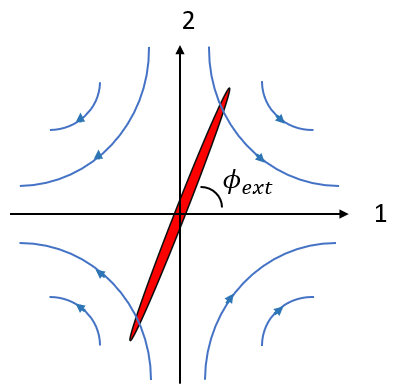}
\caption{ Schematic of a fiber rotating in a planar extensional flow given by $\bvec{u}^{\infty} = \bvec{E} \cdot \bvec{r}$, where, $\bvec{E} = E (\bvec{e}_1 \bvec{e}_1 - \bvec{e}_2 \bvec{e}_2 )$}
\fig{schematic_fiber_planar_extension} 
\end{figure}
\\[6pt] 
The coefficients $a_m$ of the even sine harmonics in equation \refeq{sine_expansion} quantify the inertial deviations from the Stokes flow result. These coefficients are computed for a range of $\n{Re}_E$ and fiber aspect ratio $\kappa$ values using the simulations from our linear-flow SBT. Since, the functions $\n{sin}(2m\phi_{ext})$ are orthogonal on $[0,\pi/2]$, the coefficients can be extracted from the computed angular-velocity curve according to, 
\begin{gather}
a_m (\n{Re}_E,\kappa) = \frac{4}{\pi} \int_{0}^{\pi/2} f(\phi_{ext}) \n{sin}(2m\phi_{ext}) \n{d}\phi_{ext} \eq{projection_for_am} 
\end{gather} 
In the simulations, the fiber is released from rest at an orientation close to the compressional axis in the first quadrant and is allowed to rotate toward the extensional axis. 
\begin{figure} 
\centering
\begin{subfigure}{0.48\textwidth}
  \includegraphics[width=\textwidth]{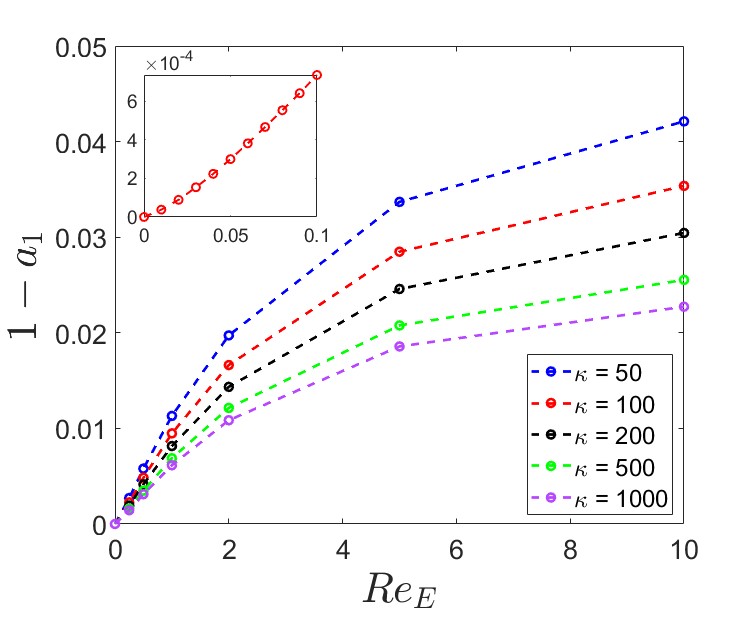}
  \caption{}
  \label{fig:sub1}
\end{subfigure}
\begin{subfigure}{0.48\textwidth}
  \includegraphics[width=\textwidth]{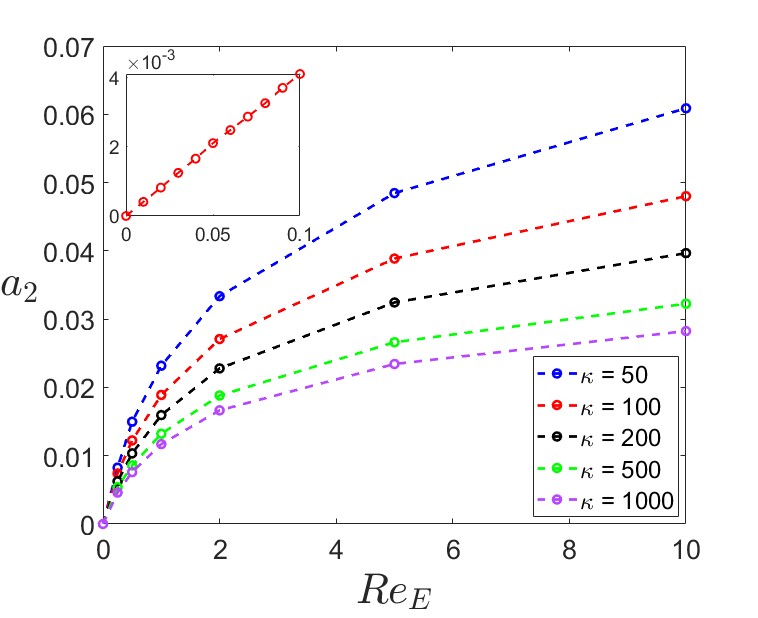}
  \caption{}
  \label{fig:sub2}
\end{subfigure}
\begin{subfigure}{0.48\textwidth}
  \includegraphics[width=\textwidth]{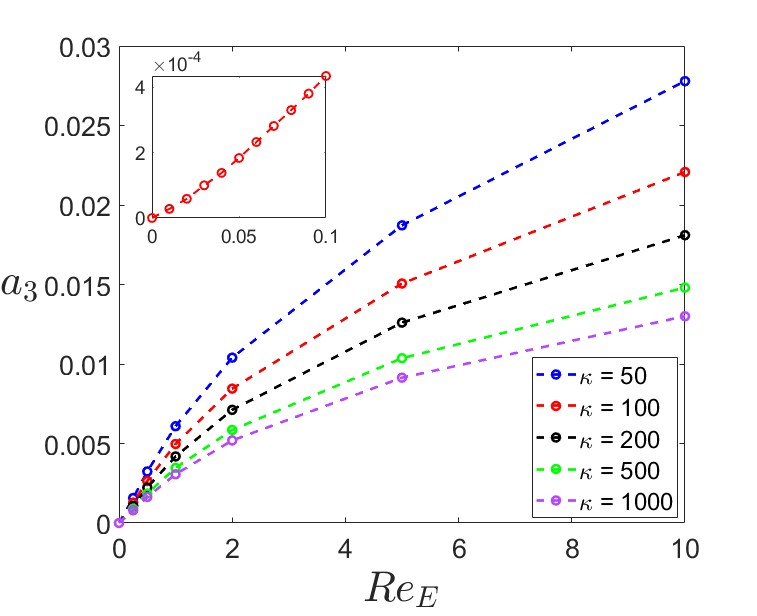}
  \caption{}
  \label{fig:sub2}
\end{subfigure} 
\caption{Variation of the first three sine-harmonic coefficients in the planar-extensional-flow-angular-velocity law (equation \refeq{sine_expansion}) with $\n{Re}_E$ and $\kappa$. Panels show (a) $1-a_1$, (b) $a_2$ and (c) $a_3$, where the coefficients $a_1$ through $a_3$ are obtained using equation \refeq{projection_for_am}. The inset in each panel shows the magnified view of the region around $\n{Re}_E$ from 0 to 0.1 for a $\kappa = 100$ fiber. }
\fig{am_vs_ReE_kappa} 
\end{figure} 
The instantaneous rotation rate is then recorded as a function of $\phi_{ext}$ along this release trajectory. Since the fiber is released from rest, the earliest part of the trajectory contains a transient associated with the initial development of the disturbance flow. 
However, in evaluating equation \refeq{projection_for_am}, as discussed already, we assume that this initial transient makes a negligible contribution to the harmonic coefficients, because it occupies a small portion of the integration interval since the fiber rotates slowly near the compressional axis. 
\\[6pt] 
Although the expansion \refeq{sine_expansion} contains infinitely many harmonics, we restrict ourselves to just the first three terms.  We have ensured that the relative L2 error of the truncated series $\epsilon_3 = || f - f_3 ||_{L^2}/||f||_{L^2}$ where, 
\begin{gather}
|| f - f_3 ||_{L^2}^2 = \int_{0}^{\pi/2} [f(\phi_{ext})-f_3(\phi_{ext})]^2 \n{d}\phi_{ext} 
\end{gather}
and $f_3(\phi_{ext})$ is the expansion \refeq{sine_expansion} truncated to the first three terms, lies below 1 percent for all $\n{Re}_E$ and $\kappa$ considered. Figures \reffig{am_vs_ReE_kappa}(a)-(c) show the first three harmonic coefficients, represented as $1-a_1$, $a_2$, and $a_3$, as functions of $\n{Re}_E$ for several aspect ratios $\kappa$. The use of $1-a_1$ rather than $a_1$ isolates the inertial correction to the leading harmonic $\n{sin}(2\phi_{ext})$. In all cases, $1-a_1$, $a_2$ and $a_3$ increase monotonically with $\n{Re}_E$ as expected, but the rate of increase decreases with increasing $\n{Re}_E$. Thus, increasing fluid inertia weakens the mode of rotation corresponding to the purely Stokesian $\n{sin}(2\phi_{ext})$ contribution and transfers part of the angular-velocity response into higher harmonics. The aspect-ratio dependence is also systematic. For fixed $\n{Re}_E$, all inertial corrections decrease with increasing $\kappa$. Thus, less slender fibers exhibit stronger deviations from the Stokes angular-velocity law, whereas highly slender fibers remain closer to the leading-order Stokes response.  This is consistent with the observation that the fluid velocity disturbance of higher aspect ratio fibers is weaker.

\subsubsection{Small-$\n{Re}_E$ behavior of the harmonic coefficient $a_2$ and comparison with \cite{subramanian2005inertial} } 

\begin{figure}
\centering
\includegraphics[width=0.5\textwidth]{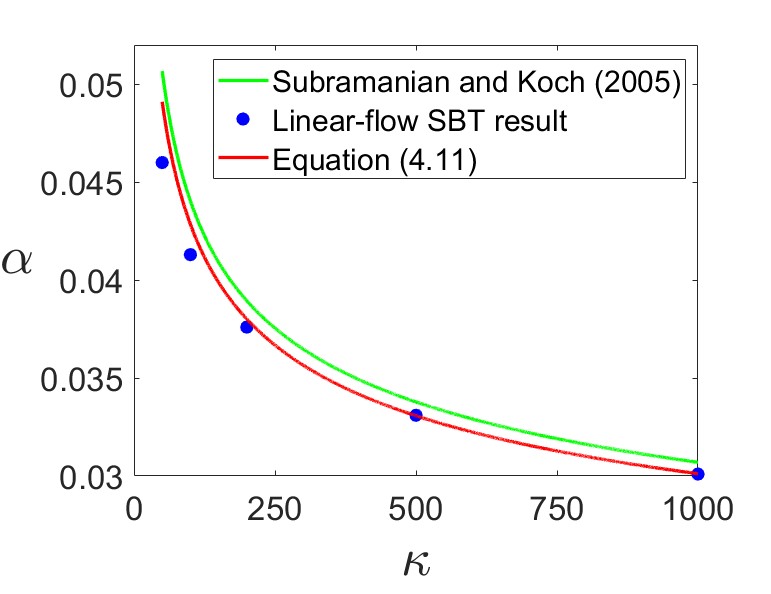}
\caption{ Aspect-ratio dependence of the slope $\alpha$, defined as the coefficient of the $O(\n{Re}_E)$ term in the small-$\n{Re}_E$ expansion of $a_2$. The blue circles represent the present linear-flow SBT results, the green solid line denotes the leading-order prediction $\alpha = 7/[30\ln(2\kappa)]$ of \cite{subramanian2005inertial}, and the red solid line represents the modified expression $\alpha = 7/{30[\ln(2\kappa)+\beta]}$ with $\beta = 0.147$. }
\fig{alpha_vs_kappa_comparison} 
\end{figure} 
The insets to figures \reffig{am_vs_ReE_kappa} (a)-(c) show the dependence of $1-a_1$, $a_2$, and $a_3$ on $\n{Re}_E$ at small Reynolds numbers. According to equation \refeq{phi_dot_loc}, the leading $O(\n{Re}_E)$ inertial correction to the angular velocity in the extensional plane contributes only to the second harmonic. Consequently, $a_2$ is expected to vary linearly with $\n{Re}_E$, whereas $1-a_1$ and $a_3$ have vanishing coefficients at $O(\n{Re}_E)$ and are expected to decrease faster than linearly as $\n{Re}_E \rightarrow 0$. The numerical results are consistent with these predictions, supporting the regular perturbation expansion at small $\n{Re}_E$. We will not pursue determining the leading nonzero higher-order corrections to $1-a_1$ and $a_3$ in this study. 
\\[6pt] 
We fit the data for $a_2$ for several fiber aspect ratios for $0 \le \n{Re}_E \le 0.1$ with a straight line given by, 
\begin{gather}
a_2 = \alpha \n{Re}_E, \eq{a2_linear_Re}
\end{gather}
passing through the origin using least squares fitting, and determine the slope $\alpha$ for each fiber aspect ratio. 
The fitted slope $\alpha$ at $O(\n{Re}_E)$ for the coefficient $a_2$ of the $\n{sin}(4\phi_{ext})$ harmonic is now compared with the small-inertia theory of \cite{subramanian2005inertial}, who derived the leading-order inertial correction to the orientation dynamics of a slender fiber in simple shear flow. Their result also implies that, in planar extensional flow, the leading $O(\n{Re}_E)$ correction appears in the $\n{sin}(4\phi_{ext})$ harmonic, with $\alpha \sim 7/[30\ln(2\kappa)]$ for $\kappa\gg 1$. 
Figure \reffig{alpha_vs_kappa_comparison} shows that the values of $\alpha$ obtained from the present linear-flow SBT simulations are in good agreement with this small-inertia prediction over the range of aspect ratios considered. Both results predict a monotonic decrease in $\alpha$ with increasing $\kappa$,  consistent with the results of the previous subsection: for fixed $\n{Re}_E$, the magnitude of the higher-harmonic inertial correction decreases as the fiber becomes more slender. To account for finite-$\kappa$ corrections, we fit the computed values of $\alpha$ to the form 
\begin{gather}
\alpha =
\frac{7/30}{\ln(2\kappa)+\beta},
\eq{alpha_asymp_1} 
\end{gather}
where $\beta$ is an $O(1)$ constant. Equivalently, $1/\alpha$ should vary linearly with $\ln(2\kappa)$, with slope $30/7$. The fitted intercept from this linear variation is $0.63$, which gives $\beta = 0.147$. The variation of $\alpha$ from equation \refeq{alpha_asymp_1} is also included in figure \reffig{alpha_vs_kappa_comparison}. The inclusion of the constant correction $\beta$ improves the agreement with the numerical results over the range of aspect ratios considered. 

\subsubsection{Determination of the constants $\lambda_1$ and $\lambda_2$ in equations \refeq{theta_dot_loc}-\refeq{phi_dot_loc} for fiber trajectory outside the extensional plane } 

We can now obtain the undetermined constants $\lambda_1$ and $\lambda_2$ in equations \refeq{theta_dot_loc}-\refeq{phi_dot_loc} for a fiber with $\kappa = 100$ at small $\n{Re}_E$. We first consider the angular-velocity equation in the extensional plane, corresponding to $\Theta = \pi/2$. Comparing equation \refeq{phi_dot_loc} with the sine-series representation in equation \refeq{sine_expansion}, and using the small-$\n{Re}_E$ linear dependence of the harmonic coefficient $a_2$ given in equation \refeq{a2_linear_Re}, gives $\alpha = \lambda_2/2$. 
\begin{bottomfigure}
\centering
\includegraphics[width=0.5\textwidth]{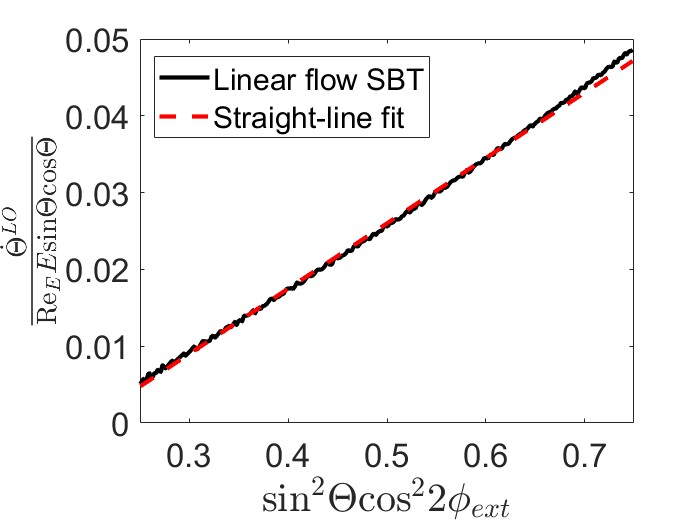}
\caption{ Variation of $\dot{\Theta}^{LO}/(\n{Re}_E E \ \n{sin}\Theta \ \n{cos}\Theta)$ against $\n{sin}^2 \Theta \ \n{cos}^2 2\phi_{ext}$ obtained using the linear-flow SBT simulation for a $\kappa = 100$ fiber rotating outside the extensional plane, and straight-line fit to the variation obtained using least-squares method. }
\fig{fit_thetadot_asp100_ReE0.1} 
\end{bottomfigure} 
For a $\kappa = 100$ fiber, the inset to figure \reffig{am_vs_ReE_kappa}(b) gives the slope $\alpha = 0.041$, and hence $\lambda_2 = 0.082$ in equations \refeq{theta_dot_loc}-\refeq{phi_dot_loc}. Thus, for $\kappa = 100$,
\begin{gather}
\frac{\dot{\Theta}^{LO}}{\n{Re}_E E \ \n{sin}\Theta \ \n{cos}\Theta} = \lambda_1 + 0.082 \n{sin}^2 \Theta \ \n{cos}^2 2\phi_{ext} \eq{theta_dot_loc_asp100}
\end{gather}
at small $\n{Re}_E$. To determine $\lambda_1$, we plot the variation of $\dot{\Theta}^{LO}/(\n{Re}_E E \ \n{sin}\Theta \ \n{cos}\Theta)$ against $\n{sin}^2 \Theta \ \n{cos}^2 2\phi_{ext}$ obtained using the linear-flow SBT simulation for a $\kappa = 100$ fiber. A straight-line fit obtained using a least-squares method over the range $\n{sin}^2 \Theta \ \n{cos}^2 2\phi_{ext} \in [0.25, 0.75]$ gives $\lambda_1 = -0.0165$ for $\kappa = 100$. The fit is shown in figure \reffig{fit_thetadot_asp100_ReE0.1}. 

\section{Conclusions} 
\sect{conclusion} 

In this paper, we have developed an inertial linear-flow SBT to model the effects of finite fluid inertia on fiber translation and rotation in a general linear imposed velocity field. The theory solves the transient linearized Navier–Stokes equations in the fiber-attached frame at the fiber-length scale, retaining convection by the relative fiber–fluid translation, fiber rotation and imposed linear flow. This outer solution is matched to a two-dimensional Navier-Stokes inner solution at the fiber-diameter scale, yielding a framework for computing the force distribution, hydrodynamic force and torque, and the resulting fiber motion. 
\\[6pt] 
Applied to a freely settling fiber in a quiescent fluid, the theory captures the transient dynamics of coupled fiber translational and rotational motions as the fiber rotates toward a broadside orientation during settling. Comparisons with quasi-steady models show that Stokesian rotational resistance becomes inaccurate once the settling Reynolds number is order unity, while an improved quasi-steady model incorporating Oseen-flow rotational resistance gives better agreement with the full transient calculation and with available experiments. The transient theory further predicts the dependence of rotation time and vertical displacement on Archimedes number and aspect ratio, identifying the regimes in which quasi-steady approximations break down.  
\\[6pt] 
In planar extensional flow, the theory shows that finite inertia produces a modest deviation of the fiber trajectory towards the extensional axis from the corresponding Jeffery trajectory when the fiber lies outside the plane of extension. For a fiber lying in the extensional plane, we find that finite inertia modifies the angular-velocity law that governs the alignment of the fiber towards the stable orientation, i.e., the extensional axis. By expanding the computed angular velocity in sine harmonics, we validate that the leading-order inertial correction appears in the $\n{sin}(4\phi_{ext})$ mode, while higher harmonics provide higher-order corrections. The leading small-$\n{Re}_E$ coefficient agrees well with the weak-inertia theory of \cite{subramanian2005inertial}, validating the formulation in the asymptotic limit and extending it to finite $\n{Re}_E$. Overall, the results demonstrate that convection of fiber-induced disturbance fields is central to finite-inertia fiber dynamics and must be retained to predict rotation, settling and alignment outside the Stokes-flow limit.

\backsection[Funding]{This work was supported by the NSF Grants 2206851 and 2535828. }

\backsection[Declaration of interests]{The authors report no conflict of interest.}

\bibliographystyle{jfm}
\bibliography{jfm} 

\end{document}